\documentclass[twocolumn, aps, prl, floatfix, superscriptaddress,  longbibliography]{revtex4-2}

\usepackage[T1]{fontenc}
\usepackage{bm}
\usepackage{graphicx}
\usepackage[dvipsnames]{xcolor}
\usepackage{amsmath, amsfonts, amssymb, amsthm, dsfont}
\usepackage[colorlinks, breaklinks, linkcolor=Blue, citecolor=Blue, urlcolor=Blue]{hyperref}

\usepackage{xcolor}
    \definecolor{darkblue}{rgb}{0,0,.65}
    \definecolor{darkgreen}{rgb}{0.3,0.6,0.3}
    \definecolor{darkorange}{rgb}{0.85,0.65,0.3}
    \definecolor{cyan1}{rgb}{0.0, 0.6, 0.6}
\usepackage{soul}
\usepackage[normalem]{ulem} % needed for \sout-command

\newcommand{\IPR}{\mathrm{IPR}}
\newtheorem{lemma}{Lemma}

\newcommand{\figfile}[1]{%
  \IfFileExists{#1}{\includegraphics[width=\linewidth]{#1}}{%
    \fbox{\parbox[c][0.45\linewidth][c]{0.95\linewidth}{\centering\small\textsf{Missing figure: \detokenize{#1}}}}}}

\begin{document}

\title{Multifractality meets Quantum Designs}

\author{Giuseppe De Tomasi}
\affiliation{CeFEMA--LaPMET, Departamento de F\'{\i}sica, Instituto Superior T\'ecnico, Universidade de Lisboa, Portugal}
\author{Ivan M.\ Khaymovich}
\affiliation{Univ. Toulouse, CNRS, Laboratoire de Physique Th\'eorique, Toulouse, France}

\date{\today}
\begin{abstract}
Ensembles of random states that reproduce the first $k$ moments of the Haar measure, known as quantum state $k$-designs, are a central resource in quantum information and a hallmark of ergodicity.
In this work, we ask whether multifractal (MF) states can be Haar-like, and show that the answer is controlled by their fractal dimensions $D_k$.
First, we derive a general lower bound on the frame potential in terms of the inverse participation ratios of the ensemble, which shows that ensembles with $D_k < 1/2$ can never form approximate $k$-designs in the frame-potential sense.
Then, we compute at leading order the frame potential of two ensembles of fractal states: sparse random states and generic MF states.
Both saturate the bound for $D_k < 1/2$ and become approximate $k$-designs for $D_k > 1/2$, with a sharp threshold at $D_k = 1/2$, even though they are non-ergodic and, for sparse states, supported on a vanishing fraction of the Hilbert space.
Finally, we apply our theory to a disordered Floquet model of many-body localization.
We show that the frame potential provides a basis-independent probe of the transition, and that our numerical results are consistent with a jump of the fractal dimensions across it.
\end{abstract}

\maketitle

% =====================================================================
\emph{Introduction.}---%
Thermalization in isolated quantum systems comes in a hierarchy of forms. In its weakest form, the expectation values of local observables relax to their thermal values, as explained by the eigenstate thermalization hypothesis~\cite{DAlessio2016, Deutsch2018}.
In its strongest form, Hilbert-space ergodicity, a time-evolved state explores the whole Hilbert space uniformly, so that the ensemble of states visited at different times forms a quantum state design~\cite{Pilatowsky2023, Pilatowsky2024, Mark2024}. This emergent randomness connects random-matrix theory, scrambling, and entanglement growth~\cite{Guhr1998, Mi2021, Page1993}, and Haar-random states are a key resource for quantum information, tomography, and simulation~\cite{Huang2020, Elben2023, Mark2023, McGinley2023, Richter2021} and for demonstrations of quantum advantage~\cite{Boixo2018, Arute2019, Acharya2024, Hangleiter2023}. Since exact Haar-random states are hard to generate, the relevant notion is that of quantum state $k$-designs~\cite{Renes2004, Ambainis2007, Gross2007}, ensembles that reproduce the first $k$ moments of the Haar measure, and hence the statistics of any experiment that uses $k$ copies of the state. Designs are generated by random circuits~\cite{Brandao2016, HunterJones2019}, emerge in projected ensembles~\cite{Cotler2023, Choi2023, Ho2022, Ippoliti2022, ClaeysLamacraft2022} and in the temporal ensembles of driven dynamics~\cite{Sierant2022, Pilatowsky2024, Nandy2026, Sur2026}, and are closely related to pseudorandom states~\cite{Ji2018, Aaronson2022, GiurgicaTiron2023, Jeronimo2023}.

Many physical systems, however, host non-ergodic extended states, which occupy only a vanishing fraction $N^{D-1}$ of the $N$ configurations of a given basis, with fractal dimension $0 < D < 1$, and are hallmarks of ergodicity breaking~\cite{Nandkishore2015, Abanin2019}. Such fractal or, more generally, multifractal (MF) states appear at the Anderson transition~\cite{Evers2008}, in random-matrix models~\cite{Kravtsov2015, Mirlin1996}, in the Fock space of many-body localized (MBL) and weakly ergodic systems~\cite{Mace2019, GDT2021, Kliczkowski_2024}. They are also relevant for quantum computation, e.g.\ for population transfer in quantum spin glasses~\cite{Kechedzhi2018, Smelyanskiy2019, Smelyanskiy2020}, and display heavy-tailed bit-string distributions, relevant for cross-entropy benchmarking~\cite{DeTomasi2019SciPost, DeTomasi2022NH}. Their fractality shows up in the enhanced fluctuations of observables diagonal in the fractal basis, reminiscent of the fading of ergodicity~\cite{Kliczkowski_2024}. Such observables are, however, a vanishing fraction of all observables, consistently with the Haar-like behavior of chaotic dynamics being itself restricted to a class of observables~\cite{Fava2025}. Indeed, surprisingly, the entanglement of random fractal states is maximal, as for Haar-random states, as long as $D > 1/2$, while its fluctuations are ergodic only close to $D = 1$~\cite{Ivan_2020}. All these probes, however, depend on the basis, on the observable, or on the bipartition. A basis-independent characterization is instead provided by the frame potential~\cite{Gross2007, Roberts2017}, which measures the distance from a $k$-design through the overlaps between the states only. This raises a natural question: how random is a MF state? In other words, can a non-ergodic ensemble form a design?

In this work, we show that the answer is controlled by the fractal dimensions $D_k$, with a sharp threshold at $D_k = 1/2$. (i) A general bound in terms of the inverse participation ratios shows that ensembles with $D_k < 1/2$ can never form approximate $k$-designs. (ii) For sparse random pure states (SRPS) and generic MF states, we compute the frame potential exactly at leading order: both saturate the bound for $D_k < 1/2$, and are approximate $k$-designs for $D_k > 1/2$, despite being non-ergodic. (iii) Since $D_k$ decreases with $k$, MF states are approximate $k$-designs only up to a maximal order $k^*$, set by $D_{k^*} = 1/2$, while for the SRPS, with a single fractal dimension, the design property holds either for all (positive integer) $k$ or for none. (iv) As an application, we show that the frame potential provides evidence for a jump of $D_k$ across the many-body localization transition of a disordered Floquet chain.
% =====================================================================

\emph{Designs and frame potential.}---%
An ensemble $\eta$ of pure states in $\mathbb{C}^N$ is a $k$-design if its $k$-th moment operator, $M^{(k)}_\eta = \mathbb{E}_{\psi \sim \eta}\big[(|\psi\rangle\langle\psi|)^{\otimes k}\big]$, coincides with that of the Haar measure $\mu_H$, $M^{(k)}_{\mu_H} = P^{(k)}_{\mathrm{sym}}/d_{\mathrm{sym}}$, where $P^{(k)}_{\mathrm{sym}}$ is the projector onto the symmetric subspace of $(\mathbb{C}^N)^{\otimes k}$, of dimension $d_{\mathrm{sym}} = \binom{N+k-1}{k}$~\cite{Mele2024}. The distance from a $k$-design is quantified by the frame potential~\cite{Gross2007, Roberts2017},
\begin{equation}
\label{eq:FP}
    \mathcal{F}^{(k)}(\eta) = \mathbb{E}_{\psi, \phi \sim \eta}\, |\langle \psi | \phi \rangle|^{2k}
    = \operatorname{Tr}\big[(M^{(k)}_\eta)^2\big] ,
\end{equation}
where $\psi$ and $\phi$ are drawn independently from $\eta$. It satisfies $\mathcal{F}^{(k)}(\eta) \ge \mathcal{F}^{(k)}(\mu_H) = d_{\mathrm{sym}}^{-1} \simeq k!/N^k$, with equality if and only if $\eta$ is a $k$-design, and controls the Hilbert--Schmidt distance from the Haar moments, $\|M^{(k)}_\eta - M^{(k)}_{\mu_H}\|_2^2 = \mathcal{F}^{(k)}(\eta) - \mathcal{F}^{(k)}(\mu_H)$~\cite{SM}. We call $\eta$ an approximate $k$-design if $\mathcal{F}^{(k)}(\mu_H)/\mathcal{F}^{(k)}(\eta) \to 1$ for $N \to \infty$.\footnote{For real states, as the eigenstates of time-reversal symmetric systems, $\mu_H$ is replaced by the orthogonal Haar measure, see Ref.~\cite{SM}.} In this case, the moments also converge in trace distance, since $\|M^{(k)}_\eta - M^{(k)}_{\mu_H}\|_1 \le [\mathcal{F}^{(k)}(\eta)/\mathcal{F}^{(k)}(\mu_H) - 1]^{1/2}$~\cite{SM}~\footnote{The converse does not hold. A ratio close to one implies that the states are also close to Haar in trace distance, i.e.\ indistinguishable from Haar-random states with $k$ copies. A vanishing ratio, however, only means that pairs of states with large overlaps are too frequent: these pairs dominate the frame potential even when they are rare, so that the states can still be indistinguishable from Haar-random ones, as for subset states~\cite{Aaronson2022, GiurgicaTiron2023, Jeronimo2023}.}. 

% =====================================================================
\emph{Fractal $\&$ Multi-fractal states.}---%
%We fix a basis $\{|j\rangle\}_{j=1}^N$, e.g.\ the computational basis of $L$ qubits, $N = 2^L$, and characterize the states by their inverse participation ratios,
%\begin{equation}
%%\label{eq:IPR}
%    \IPR_q = \sum_{j=1}^N |\langle j|\psi\rangle|^{2q} \sim N^{-\tau_q},
%    \qquad \tau_q = (q-1) D_q .
%\end{equation}
The ergodicity of a state $|\psi\rangle$ is characterized by its inverse participation ratios in a fixed basis $\{|j\rangle\}_{j=1}^N$, e.g.\ the computational basis of $L$ qubits, $N = 2^L$:
\begin{equation}
\label{eq:IPR}
    \IPR_q = \sum_{j} |\langle j|\psi\rangle|^{2q} \sim N^{-\tau_q},
    \qquad \tau_q = (q-1) D_q ,
\end{equation}
with $D_q = 1$ for ergodic states and $0 < D_q < 1$ for MF ones. $\tau_q$ is non-decreasing and concave, and $D_q$ is non-increasing in $q$. Writing $|\langle j|\psi\rangle|^2 = N^{-\alpha_j}$, the number of configurations with $\alpha_j \simeq \alpha$ scales as $N^{f(\alpha)}$, where $f(\alpha)$ is the MF spectrum  and  $\tau_q$ is its Legendre transform~\cite{Evers2008}.

We consider two ensembles of fractal states, whose amplitudes are independent random variables scaled so that $\mathbb{E}\,\|\psi\|^2 = 1$. The first one is the ensemble $\eta_S$ of SRPS~\cite{Ivan_2020},
\begin{equation}
\label{eq:SRPS}
    |\psi_S\rangle \simeq \sum_{j=1}^N \frac{r_j\, g_j}{N^{D/2}}\, |j\rangle ,
\end{equation}
where the $g_j$ are i.i.d.\ complex Gaussian variables with $\mathbb{E}|g_j|^2 = 1$, and the $r_j$ are i.i.d.\ Bernoulli variables, equal to one with probability $p = N^{D-1}$. The SRPS are random Gaussian states on a random support of $\sim N^{D}$ configurations, $\mathbb{E}\, \IPR_k = k!\, N^{-(k-1)D}$, thus having only one fractal dimension $D_q=D$ for $q>0$.

SRPS are not only a convenient theoretical model: they can be prepared in quantum simulators by combining two random circuits. A brickwork of random two-qubit gates conserving the magnetization generates a random state on the $\binom{L}{N_\uparrow}$ configurations with $N_\uparrow = \nu L$ spins up, with fractal dimension $D \simeq -\nu \log_2 \nu - (1-\nu) \log_2 (1-\nu)$ for large $L$~\cite{Hearth2026}. A subsequent random permutation circuit~\footnote{A brickwork of random two-qubit gates, each of which permutes the four configurations $|00\rangle, |01\rangle, |10\rangle, |11\rangle$ of the two qubits.} leaves all the $\IPR_q$ unchanged and scatters the support over the configuration space. After a number of layers growing approximately linearly with $L$, the frame potential of the resulting states coincides with that of SRPS with the same $D$~\cite{SM}.

The second one is the ensemble $\eta_{MF}$ of MF states with a given spectrum $f(\alpha)$,\footnote{We assume $f(\alpha)$ to be smooth, i.e.\ twice differentiable, so that the averages over $\alpha$ can be evaluated with a saddle-point approximation~\cite{SM}. This assumption can be relaxed, e.g.\ for spectra with a termination, as the one used for the numerical test in Ref.~\cite{SM}.}
\begin{equation}
\label{eq:MF}
    |\psi_{MF}\rangle \simeq \sum_{j=1}^N \frac{\sigma_g\, g_j}{N^{\alpha_j/2}}\, |j\rangle ,
\end{equation}
where the $\alpha_j$ are i.i.d.\ random variables with probability density $\rho(\alpha) \simeq \left(f^{(2)}(\alpha_0)\ln N / 2\pi\right)^{1/2} N^{f(\alpha)-1}$, so that $\#\{j:\ \alpha_j \simeq \alpha\} \sim N^{f(\alpha)}$. 
Here $f^{(2)}$ is the second derivative of the MF spectrum and $\alpha_k$ is defined by $f'(\alpha_k) = k$.
These states have a non-trivial set of fractal dimensions $D_q$ fixed by $f(\alpha)$, $\tau_q = (q-1)D_q \equiv \min_\alpha \left[q\alpha-f(\alpha)\right]$.
We fix $\sigma_g = \big( f^{(2)}(\alpha_1)/f^{(2)}(\alpha_0) \big)^{1/4}$
%\imk{%, where $f^{(2)}$ is the second derivative of the MF spectrum and $\alpha_k$ is defined by $f'(\alpha_k) = k$, 
%}
so that $\mathbb{E}\,\|\psi_{\mathrm{MF}}\|^2 = 1$. 
For both ensembles, the norm concentrates around one: $\|\psi_{S \backslash MF}\|^2 = 1 + \mathcal{O}(N^{-D_1/2})$ with probability exponentially close to one in $N^{D_1}$, so that the states can be treated analytically as normalized at leading order~\cite{SM}. Its participation ratios are given by, $\mathbb{E}\, \IPR_k
\simeq k!\, \sigma_g^{2k} \sqrt{\frac{f^{(2)}(\alpha_0)}{f^{(2)}(\alpha_k)}}\; N^{-\tau_k}$.
% =====================================================================
% =====================================================================

\emph{Analytical results.}---%
We start with a general bound. Expanding the trace in Eq.~\eqref{eq:FP} in the product basis $|\mathbf{j}\rangle = |j_1\rangle\otimes\cdots\otimes|j_k\rangle$ of $(\mathbb{C}^N)^{\otimes k}$, and keeping only the diagonal elements on the states $|j\rangle^{\otimes k}$, we obtain
\begin{equation}
    \mathcal{F}^{(k)}(\eta)
    = \sum_{\mathbf{j},\mathbf{j}'} \big|(M^{(k)}_\eta)_{\mathbf{j}\mathbf{j}'}\big|^2
    \;\ge\; \sum_{j=1}^{N} m_j^2 ,
\end{equation}
where $m_j \equiv \langle j|^{\otimes k}\, M^{(k)}_\eta\, |j\rangle^{\otimes k} = \mathbb{E}_{\psi\sim\eta}\, |\langle j|\psi\rangle|^{2k}$. By the Cauchy--Schwarz inequality, $\sum_j m_j^2 \ge \frac{1}{N}\big(\sum_j m_j\big)^2$, and, since $\sum_j m_j = \mathbb{E}_\eta\,\IPR_k$,
\begin{equation}
\label{eq:bound}
    \mathcal{F}^{(k)}(\eta) \ge \frac{\big(\mathbb{E}_\eta \IPR_k\big)^2}{N}.
\end{equation}
and thus $\frac{\mathcal{F}^{(k)}(\mu_H)}{\mathcal{F}^{(k)}(\eta)} \lesssim \frac{k!}{N^{(k-1)(1 - 2D_k)}}$. 
The derivation does not rely on any property of the computational basis, so that the bound can be optimized over all the orthonormal bases $\{|b\rangle\}$, with $\IPR_k^{(b)} = \sum_{b} |\langle b|\psi\rangle|^{2k}$,
\begin{equation}
\label{eq:bound_opt}
    \mathcal{F}^{(k)}(\eta)
    \ge \frac{1}{N}\max_{\{|b\rangle\}} \big(\mathbb{E}_{\eta}\IPR^{(b)}_k\big)^2
    \sim N^{-1-2(k-1)D^{\min}_k} ,
\end{equation}
where the maximum is taken after the ensemble averaging, so that the same basis is used for all the states, and $D^{\min}_k$ is the corresponding, smallest, fractal dimension.

The bound leaves open what happens for $D_k > 1/2$, i.e.\ whether non-ergodic states can be Haar-like at all. To answer this question, we compute exactly the frame potential of the two ensembles of Eqs.~\eqref{eq:SRPS} and~\eqref{eq:MF}~\cite{SM}.

\begin{figure}[t]
    \centering
    \figfile{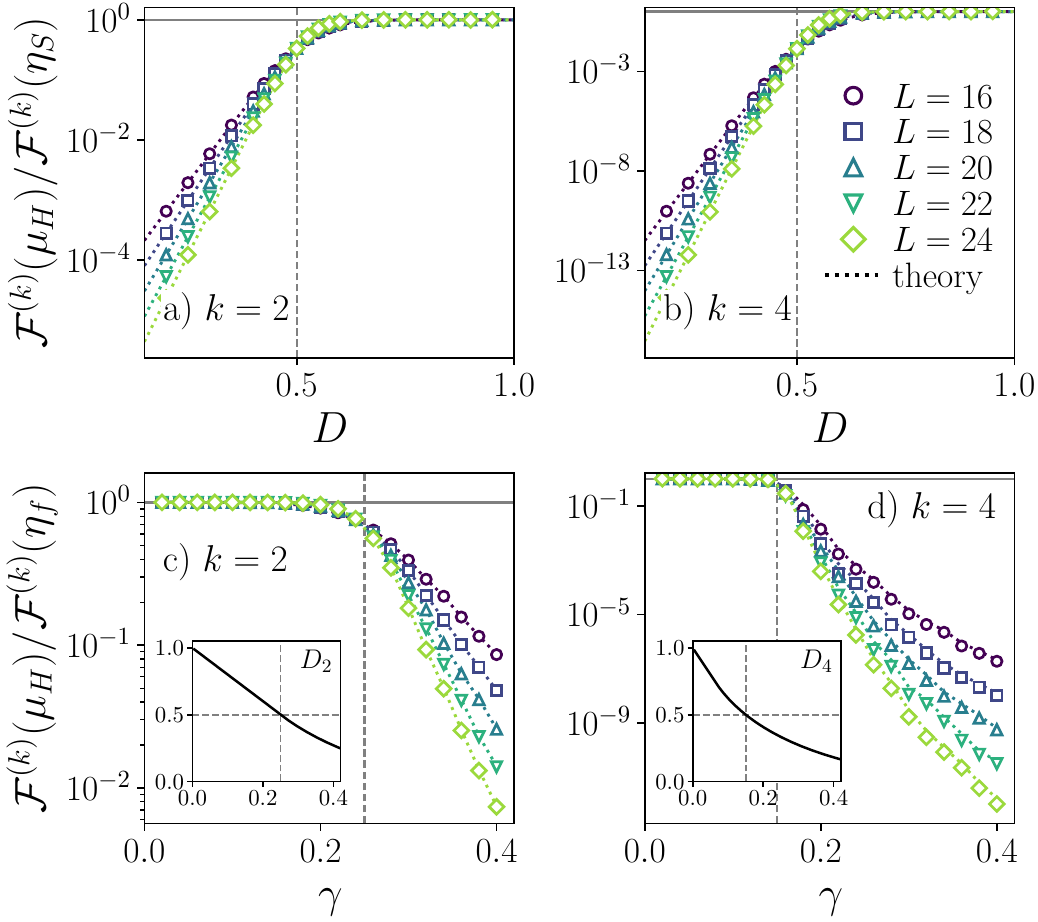}
\caption{Ratio $\mathcal{F}^{(k)}(\mu_H)/\mathcal{F}^{(k)}(\eta)$ for $k = 2$ (a, c) and $k = 4$ (b, d), for different system sizes $L$, $N = 2^L$. (a, b)~SRPS, Eq.~\eqref{eq:SRPS}, as a function of $D$; dotted lines: Eq.~\eqref{eq:FP_SRPS}. (c, d)~MF states, Eq.~\eqref{eq:MF}, with a parabolic spectrum of width $\gamma$, cut at $f(\alpha) = 0$~\cite{SM}, as a function of $\gamma$; dotted lines: Eq.~\eqref{eq:ratio_MF}, with the numerical $\mathbb{E}\,\IPR_k$. Insets: analytical fractal dimension $D_k$ as a function of $\gamma$~\cite{SM}; horizontal dashed lines: $D_k = 1/2$. 
In all main panels: Vertical dashed lines: threshold $D_k = 1/2$, at $D = 1/2$ for the SRPS, and at $\gamma = 1/4$ ($k = 2$) and $\gamma \simeq 0.150$ ($k = 4$) for the MF states. Gray lines: Haar value.}
    \label{fig:analytics}
\end{figure}

\emph{Frame potential of the SRPS.}---%
Exploiting Wick's theorem and the concentration of the norm, we obtain, at leading order in $N$, the frame potential of the SRPS~\cite{SM},
\begin{equation}
\label{eq:FP_SRPS}
    \mathcal{F}^{(k)}(\eta_S) \simeq \frac{k!}{N^{2kD}} \sum_{m=1}^{k} L(k, m)\, N^{m(2D-1)} ,
\end{equation}
where 
%$m$ is the number of distinct configurations shared by the two states, the prefactor $N^{-2kD}$ comes from the factor $N^{-D/2}$ of the amplitudes, Eq.~\eqref{eq:SRPS}, and $L(k,m) = \frac{k!}{m!}\binom{k-1}{m-1}$ are 
$L(k,m)$ the Lah numbers, which count the partitions of $k$ objects into $m$ ordered blocks~\cite{SM}. For $D = 1$, Eq.~\eqref{eq:FP_SRPS} reproduces the Haar result, since $\sum_m L(k,m)\, N!/(N-m)! = (N+k-1)!/(N-1)!$. Since the exponent $m(2D-1)$ is monotonic in $m$, the sum is dominated by one of its endpoints in the thermodynamic limit $k\simeq O(1) \ll N$. To see the origin of the two terms, expand the overlap in the basis, $\langle \psi | \phi \rangle = \sum_j \psi_j^* \phi_j$, so that $|\langle \psi | \phi \rangle|^{2k}$ is a sum over $k$ basis states $j_1, \ldots, j_k$ from $\langle \psi | \phi \rangle^k$ and $k$ from its complex conjugate. Because of the random phases, a term survives the average only if the two sets of basis states coincide, and $m$ in Eq.~\eqref{eq:FP_SRPS} is the number of distinct basis states among them~\cite{SM}. The term $m = k$, with $L(k,k) = 1$, in which the $k$ basis states are all different, gives the Haar value $k!/N^k$. The term $m = 1$, with $L(k,1) = k!$, in which all of them coincide, so that the two states overlap on a single basis state, gives $(\mathbb{E}\, \IPR_k)^2/N$, i.e.\ it saturates the bound of Eq.~\eqref{eq:bound}. As a result,
\begin{equation}
\label{eq:ratio_SRPS}
    \frac{\mathcal{F}^{(k)}(\mu_H)}{\mathcal{F}^{(k)}(\eta_S)} \simeq
    \begin{cases}
        1 - k(k-1)\, N^{-(2D-1)} , & D > 1/2 , \\[1pt]
        a_k^{-1} , & D = 1/2 , \\[1pt]
        \dfrac{1}{k!}\, N^{-(k-1)(1-2D)} , & D < 1/2 ,
    \end{cases}
\end{equation}
where $a_k = \sum_m L(k,m) = 1, 3, 13, 73, \ldots$. The threshold $D = 1/2$ is sharp and independent of $k$. For $D > 1/2$, the SRPS are approximate $k$-designs for any fixed $k$, and the subleading $m$th term has additional prefactor $\sim\left(k^2\, N^{-(2D-1)}\right)^{k-m}$, thus, it shows that all such terms remain subleading up to $k\leq k_* \sim N^{D - 1/2}$, although they are supported on a vanishing fraction $N^{D-1}$ of the Hilbert space. Exactly at the threshold, all the terms of Eq.~\eqref{eq:FP_SRPS} are of the same order, and the ratio tends to the finite value $a_k^{-1} < 1$. 
Figure~\ref{fig:analytics}(a), (b) shows the ratio $\mathcal{F}^{(k)}(\mu_H)/\mathcal{F}^{(k)}(\eta_S)$ as a function of $D$ for several system sizes $N = 2^L$, in good agreement with Eq.~\eqref{eq:FP_SRPS}.

\emph{Frame potential of multifractal states.}---%
For the MF states of Eq.~\eqref{eq:MF}, the averages over the $\alpha_j$ can be evaluated with a saddle-point approximation for large $N$, and the concavity of $\tau_q$ implies that only two contributions survive at leading order~\cite{SM}: %the two states share either $k$ distinct configurations, each once, or a single configuration, $k$ times. This gives
\begin{equation}
    \mathcal{F}^{(k)}(\eta_{MF}) \simeq \frac{k!}{N^{k}} + (k!)^2\, \sigma_g^{4k}\, \frac{f^{(2)}(\alpha_0)}{f^{(2)}(\alpha_k)}\, N^{-2\tau_k - 1}.
\end{equation}
Since the second term equals $(\mathbb{E}\, \IPR_k)^2/N$, the dominant contribution to the result can be written in the compact form
\begin{equation}
\label{eq:FP_MF}
    \mathcal{F}^{(k)}(\eta_{MF}) \simeq \frac{k!}{N^{k}} + \frac{\big(\mathbb{E}\, \IPR_k\big)^2}{N} ,
\end{equation}
for $k \ge 2$, which is the same leading behavior for SRPS.
%where the normalization of the states fixes the coefficient of the first term to the Haar value~\cite{SM}. 
Therefore,
\begin{equation}
\label{eq:ratio_MF}
\begin{split}
    \frac{\mathcal{F}^{(k)}(\mu_H)}{\mathcal{F}^{(k)}(\eta_{MF})} &\simeq \Big[ 1 + \frac{N^{k-1}}{k!} \big(\mathbb{E}\, \IPR_k\big)^2 \Big]^{-1} \\
    &\sim
    \begin{cases}
        1 , & D_k > 1/2 , \\
        N^{-(k-1)(1 - 2D_k)} , & D_k < 1/2 .
    \end{cases}
\end{split}
\end{equation}
The threshold is again at $1/2$, but now %for the fractal dimension $D_k$ of the same order $k$ as the design, and its position depends only on $D_k$, 
its position depends only on the fractal dimension $D_k$ of the same order $k$ as the design,
not on the rest of $f(\alpha)$.
For $D_k < 1/2$ the bound of Eq.~\eqref{eq:bound} is saturated, while for $D_k > 1/2$ the MF states are approximate $k$-designs. Since $D_k$ decreases with $k$, this has a striking consequence: a MF ensemble is an approximate $k$-design for $k < k^*$, and fails to be one for $k > k^*$, where $D_{k^*} = 1/2$. 
Multifractality thus sets a maximal design order, which is absent for the SRPS, where $D_k = D$ does not depend on $k$. We test these predictions numerically on MF states with a parabolic spectrum, restricted to its positive part, $f(\alpha) = 1 - (\alpha - 1 - \gamma)^2/(4\gamma)$ for $\alpha \ge \alpha_- = (1 - \sqrt{\gamma})^2$, which gives~\cite{SM}
\begin{equation}
\label{eq:Dq_parabolic}
    D_q(\gamma) =
    \begin{cases}
        1 - \gamma q, & 0 \le q \le 1/\sqrt{\gamma} , \\[2mm]
        \dfrac{q\, (1 - \sqrt{\gamma})^2 }{q - 1} , & q > 1/\sqrt{\gamma} .
    \end{cases}
\end{equation}
The parameter $\gamma$ thus tunes the fractal dimensions $D_q$, see the insets of Fig.~\ref{fig:analytics}(c),~(d). Figure~\ref{fig:analytics}(c),~(d) shows the ratio $\mathcal{F}^{(k)}(\mu_H)/\mathcal{F}^{(k)}(\eta_{MF})$ as a function of $\gamma$, in good agreement with the prediction of Eq.~\eqref{eq:ratio_MF}.

Equations~\eqref{eq:FP_SRPS} and~\eqref{eq:FP_MF} thus share the same structure, $\mathcal{F}^{(k)} \simeq k!/N^k + (\mathbb{E}\, \IPR_k)^2/N$ away from the threshold. The frame potential receives two competing contributions: pairs of states whose supports overlap on many configurations, which reproduce the Haar value, and pairs of states that share a single configuration on which both are concentrated, whose contribution is controlled by the participation ratio. The latter wins as soon as the states are too sparse, $D_k < 1/2$, and then saturates the bound of Eq.~\eqref{eq:bound}. Figure~\ref{fig:analytics} confirms these predictions numerically for both ensembles.

\begin{figure}[t]
    \centering
    \figfile{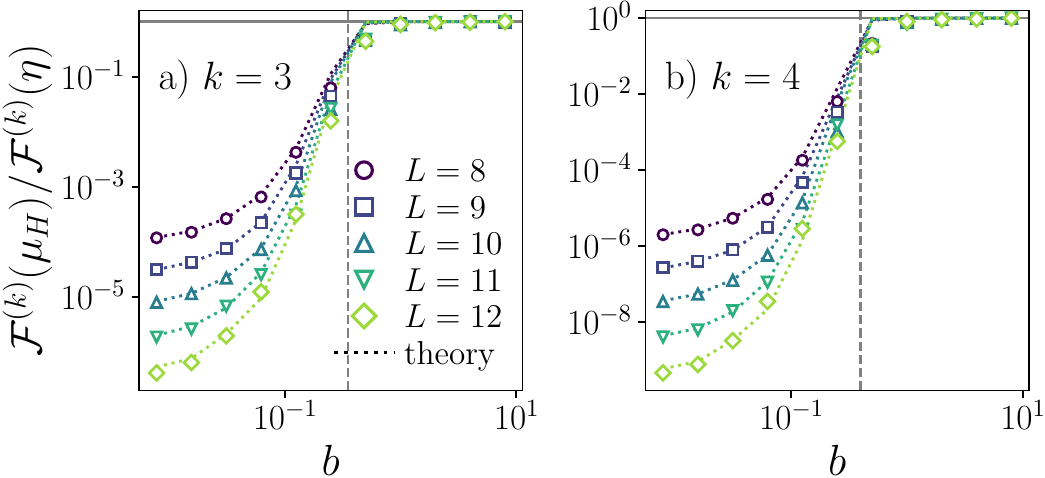}
\caption{Ratio $\mathcal{F}^{(k)}(\mu_H)/\mathcal{F}^{(k)}(\eta)$ for the eigenstates of the critical PLRBM as a function of the bandwidth $b$, for $k = 3$ (a) and $k = 4$ (b), and $L = 8, \ldots, 12$. Dotted lines: Eq.~\eqref{eq:ratio_MF}, evaluated with the numerical $\mathbb{E}_\eta\, \IPR_k$ and the exact Haar value. Vertical dashed lines: threshold $D_k = 1/2$, from the measured $D_k$ at the largest $L$. Solid gray line: Haar value, $\mathcal{F}^{(k)}(\mu_H)/\mathcal{F}^{(k)}(\eta) = 1$.}
    \label{fig:PLRBM}
\end{figure}

% =====================================================================
\emph{Applications.}---%
We now test these results on the eigenstates of physical systems, for which no exact solution is available. In all cases, $\eta$ is the ensemble of eigenstates from the middle of the spectrum, one per disorder realization, and the dotted lines show the bound of Eq.~\eqref{eq:bound}, evaluated with the numerical $\mathbb{E}_\eta\, \IPR_k$. The first example is the critical power-law banded random matrix ensemble (PLRBM)~\cite{Mirlin1996}, $H_{ij} = \mu_{ij}\,[1 + (|i-j|/b)^2]^{-1/2}$, with $\mu_{ij}$ complex Gaussian random variables~\footnote{$\mu_{ij} = \mu_{ji}^\star$.} and $1\leq i,j\leq N = 2^L$. Its eigenstates are MF, with weak multifractality, $D_q \to 1$, for $b \gg 1$ and strong multifractality $f(\alpha)\to \alpha/2$, $0<\alpha<2$, for $b \ll 1$. As shown in Fig.~\ref{fig:PLRBM}, the ratio $\mathcal{F}^{(k)}(\mu_H)/\mathcal{F}^{(k)}(\eta)$ approaches unity for large $b$, at which $D_k(b)>1/2$, while it is strongly suppressed and decreases with $L$ for small $b$, where the data closely follow the analytical prediction of Eq.~\eqref{eq:ratio_MF} for MF states~\footnote{In this case the comparison value is the frame potential for real wave-function. Furthermore, results for the Rosenzweig--Porter model, whose eigenstates are a physical realization of the SRPS, are presented in the Supplemental Material~\cite{SM}, and confirm the threshold $D = 1/2$}.

\begin{figure}[t]
    \centering
    \figfile{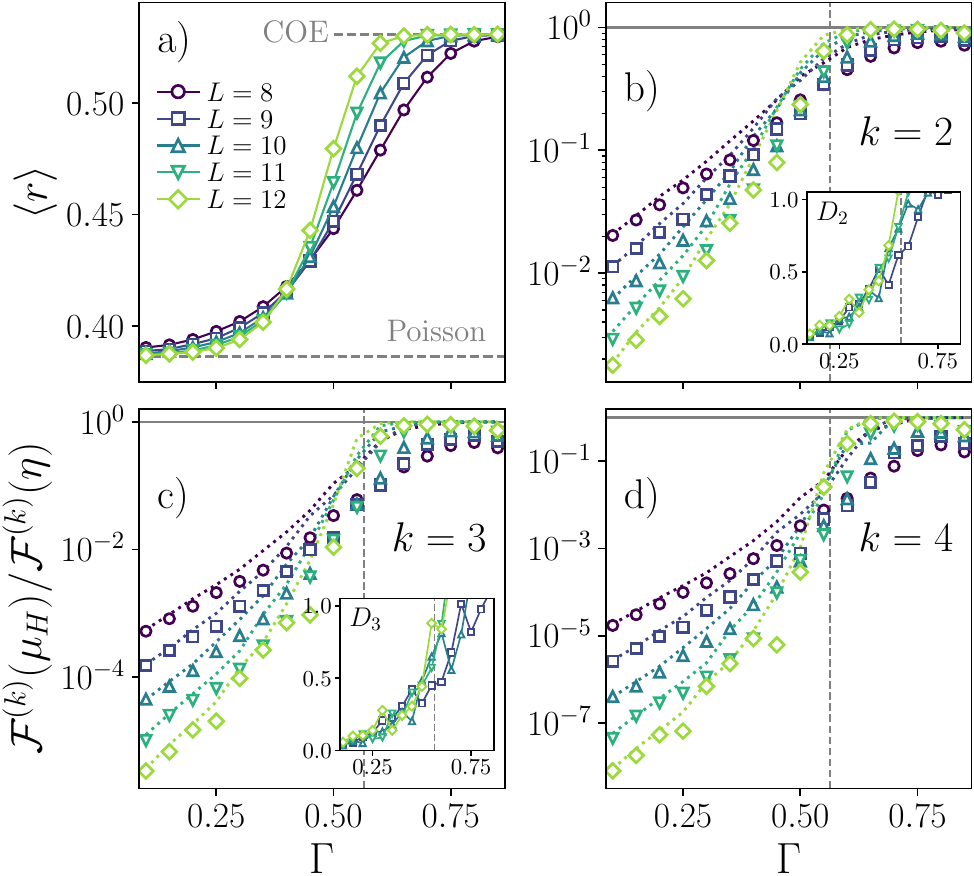}
\caption{Disordered Floquet chain as a function of $\Gamma$, for $L = 8, \ldots, 12$. a) Mean ratio of consecutive quasi-energy spacings $\langle r \rangle$; dashed lines: COE and Poisson values. b)--d) Ratio $\mathcal{F}^{(k)}(\mu_H)/\mathcal{F}^{(k)}(\eta)$ for $k = 2, 3, 4$, with respect to the orthogonal Haar measure; dotted lines: Eq.~\eqref{eq:ratio_MF}, evaluated with the numerical $\mathbb{E}\,\IPR_k$ and the exact orthogonal Haar value; gray line: Haar value. Insets: fractal dimensions $D_k$, from the discrete logarithmic derivative of $\mathbb{E}\, \IPR_k$ between consecutive sizes. Vertical dashed lines: $\Gamma^*$, at which $\langle r \rangle$ for $L = 12$ departs from the COE value, $\tilde r = (\langle r \rangle - r_{\mathrm{P}})/(r_{\mathrm{COE}} - r_{\mathrm{P}}) = 0.9$.}
    \label{fig:Floquet}
\end{figure}

The second example is a genuinely many-body system, the disordered Floquet spin-$1/2$ chain of Ref.~\cite{Zhang2016}, a minimal model for the MBL transition, with Floquet operator $U = e^{-i\frac{\tau}{2} H_x} e^{-i\tau H_z} e^{-i\frac{\tau}{2} H_x}$, where $H_x = g\Gamma \sum_j \sigma^x_j$ and $H_z = \sum_j \sigma^z_j \sigma^z_{j+1} + \sum_j (h + g\sqrt{1-\Gamma^2}\, G_j) \sigma^z_j$, with $G_j$ standard Gaussian variables and $(g, h, \tau) = (0.9045, 0.8090, 0.8)$. The parameter $\Gamma$ tunes the system from a trivially localized regime, $\Gamma \to 0$, to a clean, rapidly thermalizing one, $\Gamma \to 1$, with an MBL transition at $\Gamma_c \simeq 0.3$ and strong finite-size drifts~\cite{Zhang2016}. Since energy is not conserved, the ergodic eigenstates are expected to be featureless, and, since $U$ is symmetric, the reference is the orthogonal Haar measure.

Figure~\ref{fig:Floquet} shows the level statistics $\langle r \rangle$~\footnote{The mean ratio of consecutive level spacings is $\langle r \rangle = \langle \min(s_n, s_{n+1}) / \max(s_n, s_{n+1}) \rangle$, where $s_n = \theta_{n+1} - \theta_n$ are the spacings between consecutive quasi-energies (or energies), and the average is taken over the spectrum and over disorder realizations. It takes the value $r_{\mathrm{P}} = 2\ln 2 - 1 \simeq 0.386$ for Poisson statistics, and $r_{\mathrm{COE}} \simeq r_{\mathrm{GOE}} \simeq 0.531$ for the circular and Gaussian orthogonal ensembles.}. At small $\Gamma$, $\langle r \rangle \approx 2\ln 2 - 1$, its Poisson value, which signals the emergence of integrability in the MBL phase, while at larger $\Gamma$, $\langle r \rangle$ saturates to its circular orthogonal ensemble (COE) value, $\langle r \rangle_{\mathrm{COE}} \simeq 0.53$, characteristic of the ergodic phase. Figure~\ref{fig:Floquet} also shows the ratio $\mathcal{F}^{(k)}(\mu_H)/\mathcal{F}^{(k)}(\eta)$ for $k = 2, 3, 4$, and the fractal dimensions $D_k$. In the ergodic regime, $\mathcal{F}^{(k)}(\mu_H)/\mathcal{F}^{(k)}(\eta)$ approaches one with increasing $L$, while in the MBL regime it is strongly suppressed and almost saturates the bound of Eq.~\eqref{eq:bound}. Remarkably, within the accessible system sizes, the ratio, $\langle r \rangle$, and $D_k$ all depart from their ergodic values at approximately the same $\Gamma^*$.
This can be understood as follows. If $D_k$ decreased continuously from one upon decreasing $\Gamma$, the eigenstates would go through a fractal regime with $1/2 < D_k < 1$, where, according to Eqs.~\eqref{eq:ratio_SRPS} and~\eqref{eq:ratio_MF}, they would still be approximate $k$-designs, while the level statistics would already signal the loss of ergodicity. We do not observe such a window: within the accessible sizes, the eigenstates go directly from $D_k = 1$ to $D_k < 1/2$. This is consistent with a jump of the fractal dimensions at the MBL transition, $\Delta D_k > 1/2$, as proposed for Hamiltonian MBL systems~\cite{Mace2019, GDT2021}, and shows that the frame potential provides not only an independent probe of the size of the jump, but also a natural quantity to characterize the MBL transition, which is basis independent like spectrum probes $r$-statistics and formal spectral form, and unlike other probes e.g. entanglement entropy. Results for the random-field quantum Ising chain of Ref.~\cite{Imbrie2016}, where energy conservation induces strong finite-size effects, are discussed in the Supplemental Material~\cite{SM}.

% =====================================================================
\emph{Conclusions.}---%
We have shown that the ability of fractal states to mimic Haar-random states is controlled by their fractal dimensions, with a sharp threshold at $D_k = 1/2$. Below the threshold, a general bound in terms of the inverse participation ratio rules out the design property for any ensemble. Above it, both SRPS and generic MF states become approximate $k$-designs, although they are non-ergodic and supported on a vanishing fraction of the Hilbert space. This explains why the entanglement of fractal states with $D_k > 1/2$ is maximal~\cite{Ivan_2020, Companion}, and turns the frame potential into a probe of the fractal dimensions of physical eigenstates, as we have shown for the MBL transition. Unlike the participation ratios and the entanglement entropy, and like the level-spacing statistics, the frame potential is invariant under any unitary transformation, and therefore does not depend on the choice of a basis or of a bipartition: it may thus provide a useful basis-independent probe of MBL and, more generally, of ergodicity-breaking transitions. Note that this basis-independence is consistent with the bound via the basis-dependent IPR in a sense of basis minimization after the IPR calculation Eq.~\eqref{eq:bound_opt}. This puts additional piece to the optimal-basis discussion of the correspondence between spectral and spatial properties across localization transitions~\cite{Chalker1996_chi_Dq-1,Chalker1996_chi_Dq-2,Bogomolny2011_chi_1-Dq,Jiricek2026_chi_1-D1}. Our results open several directions: the relation between frame-potential designs and the weaker notion of closeness in trace distance, relevant for pseudorandom states~\cite{Aaronson2022, GiurgicaTiron2023, Jeronimo2023}; the design properties of projected ensembles~\cite{Cotler2023, Ho2022} generated from fractal states; and the experimental measurement of the frame potential of fractal states with randomized measurements~\cite{Elben2023}, using the preparation protocol proposed here.

\emph{Note added}---During the preparation of this manuscript,
we became aware of independent works by Kumar Das and Achilleas Lazarides that consider the deep thermalization in the projected ensembles, based on the RP model and k-design. 

%Both works appeared in the same arXiv posting, and we thank the authors for coordinating submission.

\emph{Acknowledgments.}---We thank Kumar Das, Sthitadhi Roy, Budhaditya Bhattacharjee, and Pratik Nandy for helpful and stimulating discussions. We also thank the organizers of the program ``Quantum Matter beyond Ergodicity and Thermalization'' and the International Institute of Physics (IIP) in Natal, where part of this work was done, for their hospitality.
I.M.K. acknowledges support by the French National Research Agency (ANR) under the France 2030 program, 
in subprograms "Choose France for Science", reference ``ANR-25-CFFS-0019'', and 
the TIRIS (Toulouse Initiative for Research's Impact on Society) Blockbuster Programme, reference ``ANR-22-EXES-0015'', the Occitanie region, the European Regional Development Fund (ERDF), and the European Union NextGenerationEU.

\bibliography{Ref}

% =====================================================================
% =====================  SUPPLEMENTAL MATERIAL  =======================
% =====================================================================
\clearpage
\onecolumngrid
\begin{center}
\textbf{\large Supplemental Material for ``Multifractality meets quantum designs''}\\[2mm]
Giuseppe De Tomasi and Ivan M.\ Khaymovich
\end{center}
\twocolumngrid

\setcounter{equation}{0}
\setcounter{figure}{0}
\setcounter{section}{0}
\setcounter{table}{0}
\renewcommand{\theequation}{S\arabic{equation}}
\renewcommand{\thefigure}{S\arabic{figure}}
\renewcommand{\thesection}{S\arabic{section}}
\renewcommand{\thetable}{S\arabic{table}}

% =====================================================================
\section{Designs and frame potential}
\label{sec:S_designs}

In this section we collect the definitions and properties of quantum state designs used in the main text~\cite{Mele2024}. Let $\eta$ be a probability distribution over pure states in $\mathbb{C}^N$. Its $k$-th moment operator is
\begin{equation}
\label{eq:S_moment}
    M^{(k)}_\eta = \mathbb{E}_{\psi \sim \eta} \left[ \left(|\psi\rangle \langle \psi |\right)^{\otimes k} \right] ,
\end{equation}
and $\eta$ is a $k$-design if $M^{(k)}_\eta = M^{(k)}_{\mu_H}$, where $\mu_H$ is the Haar measure on the unit sphere. If $\eta$ is a $k$-design, it is also a $t$-design for all $t \le k$. For the Haar measure,
\begin{equation}
\label{eq:S_Haar_moment}
    M^{(k)}_{\mu_H} = \frac{P^{(k)}_{\mathrm{sym}}}{d_{\mathrm{sym}}}, \qquad d_{\mathrm{sym}} = \operatorname{Tr} P^{(k)}_{\mathrm{sym}} = \binom{N + k - 1}{k},
\end{equation}
where $P^{(k)}_{\mathrm{sym}} = \frac{1}{k!} \sum_{\sigma \in \Sigma_k} V_N(\sigma)$ is the projector onto the symmetric subspace of $(\mathbb{C}^N)^{\otimes k}$, $\Sigma_k$ is the symmetric group, and $V_N(\sigma)$ permutes the $k$ copies,
\begin{equation}
    V_N(\sigma)\, |\psi_1 \rangle \otimes \cdots \otimes |\psi_k\rangle = |\psi_{\sigma^{-1}(1)} \rangle \otimes \cdots \otimes |\psi_{\sigma^{-1}(k)} \rangle .
\end{equation}

\subsection{Frame potential} The $k$-th frame potential of $\eta$ is
\begin{equation}
\label{eq:S_FP_def}
    \mathcal{F}^{(k)}(\eta) = \mathbb{E}_{\psi, \phi \sim \eta} \left[ |\langle \psi |\phi\rangle|^{2k} \right],
\end{equation}
where $\psi$ and $\phi$ are drawn independently from $\eta$. Since $|\langle\psi|\phi\rangle|^{2k} = \operatorname{Tr}\big[(|\psi\rangle\langle\psi|)^{\otimes k} (|\phi\rangle\langle\phi|)^{\otimes k}\big]$, and the moment operator is Hermitian,
\begin{equation}
\label{eq:S_FP_norm}
    \mathcal{F}^{(k)}(\eta) = \operatorname{Tr}\big[(M^{(k)}_\eta)^2\big] = \big\| M^{(k)}_\eta \big\|_2^2 ,
\end{equation}
where $\|A\|_2 = \sqrt{\operatorname{Tr}[A^\dagger A]}$ is the Hilbert--Schmidt norm. Moreover, since $(|\psi\rangle\langle\psi|)^{\otimes k}$ is supported on the symmetric subspace, $\operatorname{Tr}\big[M^{(k)}_\eta M^{(k)}_{\mu_H}\big] = \operatorname{Tr}\big[(M^{(k)}_{\mu_H})^2\big] = 1/d_{\mathrm{sym}}$, and therefore
\begin{equation}
\label{eq:S_HS_distance}
\begin{split}
    \big\| M^{(k)}_\eta - M^{(k)}_{\mu_H} \big\|_2^2
    &= \mathcal{F}^{(k)}(\eta) - \mathcal{F}^{(k)}(\mu_H) , \\
    \mathcal{F}^{(k)}(\mu_H) &= \binom{N+k-1}{k}^{-1}.
\end{split}
\end{equation}
Hence $\mathcal{F}^{(k)}(\eta) \ge \mathcal{F}^{(k)}(\mu_H)$, with equality if and only if $\eta$ is an exact $k$-design, so that $0 < \mathcal{F}^{(k)}(\mu_H)/\mathcal{F}^{(k)}(\eta) \le 1$. Since $M^{(k)}_\eta - M^{(k)}_{\mu_H}$ is supported on the symmetric subspace, of dimension $d_{\mathrm{sym}}$, the inequality $\|A\|_1 \le \sqrt{\operatorname{rank} A}\, \|A\|_2$ also bounds the trace distance,
\begin{equation}
\label{eq:S_trace_distance}
    \big\| M^{(k)}_\eta - M^{(k)}_{\mu_H} \big\|_1
    \le \sqrt{\frac{\mathcal{F}^{(k)}(\eta)}{\mathcal{F}^{(k)}(\mu_H)} - 1} ,
\end{equation}
where $\|A\|_1 = \operatorname{Tr}\sqrt{A^\dagger A}$ is the trace norm.

\emph{Real states.} For real states, as the eigenstates of systems with time-reversal symmetry, the reference is the orthogonal Haar measure on the real unit sphere, for which
\begin{equation}
\label{eq:S_FP_orth}
\begin{split}
    \mathcal{F}^{(k)}_{\mathrm{O}}(\mu_H) &= \frac{(2k-1)!!}{N(N+2)\cdots(N+2k-2)} \\
    &\simeq \frac{(2k-1)!!}{N^k} .
\end{split}
\end{equation}

% =====================================================================
\section{Norm concentration}
\label{sec:S_norm}

With the definition of Eq.~\eqref{eq:SRPS}, the squared norm of an SRPS,
\begin{equation}
    S \equiv \| \psi_S \|^2 = \frac{1}{N^{D}} \sum_{j=1}^{N} Y_j ,
    \qquad Y_j = r_j |g_j|^2 ,
\end{equation}
is a sum of i.i.d.\ variables with $\mathbb{E}\, Y_j = p = N^{D-1}$, so that $\mathbb{E}\, S = N p / N^D = 1$. We now show that $S$ concentrates around one, so that the states of Eq.~\eqref{eq:SRPS} can be treated as normalized at leading order. Since $S - 1 = N^{-D} \sum_j (Y_j - p)$ is a sum of i.i.d.\ \emph{centered} random variables, we can use a Bernstein-type estimate, for which we need to control the generating function of a single term~\cite{Speicher2023, Vershynin2018}.

\begin{lemma}
\label{lemma:mgf}
For all $|\lambda| \le 1/2$,
\begin{equation}
    \mathbb{E}\, e^{\lambda (Y_j - p)} \le e^{2 p \lambda^2}.
\end{equation}
\end{lemma}
\begin{proof}
Since $g_j$ is a complex Gaussian variable with $\mathbb{E}|g_j|^2 = 1$, the generating function of $|g_j|^2$ is
\begin{equation}
    \mathbb{E}\, e^{\lambda |g_j|^2} = \int \frac{d^2 g}{\pi}\, e^{-|g|^2 (1-\lambda)} = \frac{1}{1-\lambda}, \qquad \lambda < 1.
\end{equation}
Averaging also over the Bernoulli variable $r_j$, and using $1 + x \le e^x$,
\begin{equation}
\begin{split}
    \mathbb{E}\, e^{\lambda (Y_j - p)} &= e^{-\lambda p} \left( 1 - p + \frac{p}{1-\lambda} \right) \\
    &= e^{-\lambda p} \left( 1 + \frac{p\lambda}{1-\lambda} \right) \\
    &\le \exp\left( -\lambda p + \frac{p \lambda}{1-\lambda} \right) = \exp\left( \frac{p \lambda^2}{1-\lambda} \right).
\end{split}
\end{equation}
For $|\lambda| \le 1/2$ we have $1/(1-\lambda) \le 2$, which proves the claim.
\end{proof}

By independence and Lemma~\ref{lemma:mgf}, for $0 < \lambda \le 1/2$,
\begin{equation}
    \mathbb{E}\, e^{\lambda \sum_j (Y_j - p)} = \prod_{j=1}^{N} \mathbb{E}\, e^{\lambda (Y_j - p)} \le e^{2 N p \lambda^2} = e^{2 N^D \lambda^2}.
\end{equation}
Using Markov's inequality on the exponential, for $\delta > 0$,
\begin{equation}
\begin{split}
    \mathbb{P}\left\{ S - 1 \ge \delta \right\}
    &= \mathbb{P}\Big\{ \sum_j (Y_j - p) \ge \delta N^D \Big\} \\
    &\le \inf_{0 < \lambda \le 1/2} \exp\left( -\lambda \delta N^D + 2 N^D \lambda^2 \right).
\end{split}
\end{equation}
The exponent is minimized at $\lambda_0 = \delta/4$, which is admissible for $0 \le \delta \le 2$, and its minimum is $-N^D \delta^2/8$. The lower tail $\mathbb{P}\{ S - 1 \le -\delta \}$ is bounded in the same way using $-\lambda$, so that
\begin{equation}
\label{eq:S_conc_S}
    \mathbb{P}\left\{ |S - 1| \ge \delta \right\} \le 2 \exp\left( -\frac{N^D \delta^2}{8} \right), \qquad 0 \le \delta \le 2 .
\end{equation}
The same bound holds for the norm itself: since $|S - 1| = \big|\|\psi_S\| - 1\big| \big(\|\psi_S\| + 1\big) \ge \big|\|\psi_S\| - 1\big|$,
\begin{equation}
\label{eq:relative_concentration}
    \mathbb{P}\left\{ \big| \|\psi_S\| - 1 \big| \ge \delta \right\} \le 2 \exp\left( -\frac{N^D \delta^2}{8} \right) .
\end{equation}
Thus, with probability exponentially close to one in $N^D$, $\|\psi_S\|^2 = 1 + \mathcal{O}(N^{-D/2})$, consistently with $\mathrm{Var}\, S = N(2p - p^2)/N^{2D} \simeq 2 N^{-D}$. This justifies treating the states of Eq.~\eqref{eq:SRPS} as normalized in the main text: replacing $\psi_S$ by $\psi_S/\|\psi_S\|$ changes the frame potential and the inverse participation ratios only by relative corrections of order $N^{-D/2}$.

The concentration can also be checked on all the moments of $S$. Expanding $S^k$ with the multinomial theorem, the sites with $n_j = 0$ contribute $\mathbb{E}\, Y_j^0 = 1$, while those with $n_j \ge 1$ contribute $\mathbb{E}\, Y_j^{n_j} = \mathbb{E}[r_j]\, \mathbb{E}|g_j|^{2n_j} = n_j!\, p$, since $r_j^{n_j} = r_j$. Grouping the terms according to the number $m$ of non-zero $n_j$, there are $\binom{N}{m}$ ways of choosing the occupied sites and $\binom{k-1}{m-1}$ ways of distributing $k$ among them, each term contributing $\binom{k}{n_1, \ldots, n_N} \prod_j n_j!\, p = k!\, p^m$. Therefore,
\begin{equation}
\begin{split}
    \mathbb{E}\, S^{k} &= \frac{k!}{N^{kD}} \sum_{m=1}^{k} \binom{N}{m} \binom{k-1}{m-1} p^{m} \\
    &= 1 + \mathcal{O}(N^{-D}) ,
\end{split}
\end{equation}
since, for large $N$, $\binom{N}{m} p^m \simeq N^{mD}/m!$, so that the sum is dominated by $m = k$. Thus $\mathbb{E}\, \|\psi_S\|^{2k} \simeq \big(\mathbb{E}\, \|\psi_S\|^{2}\big)^k = 1$, consistently with Eq.~\eqref{eq:relative_concentration}. 
Using similar argument one can prove the concentration of the norm also for multifractal (MF) states defined in the main text.

% =====================================================================
\section{General bound}
\label{sec:S_bound}

Here we prove the bound of Eq.~\eqref{eq:bound}. Let us consider an ensemble $\eta$ of states characterized by the inverse participation ratios in the basis $\{|j\rangle\}$,
\begin{equation}
    \IPR_k = \sum_{j=1}^{N} |\langle j|\psi\rangle|^{2k} ,
    \qquad
    \mathbb{E}_\eta\, \IPR_k \sim N^{-(k-1)D_k} .
\end{equation}
We start from the expression of the frame potential in terms of the moment operator, Eq.~\eqref{eq:S_FP_norm}. Expanding the trace in the product basis $|\mathbf{j}\rangle = |j_1\rangle\otimes\cdots\otimes|j_k\rangle$ of $(\mathbb{C}^N)^{\otimes k}$, and keeping only the diagonal elements on the states $|j\rangle^{\otimes k}$, we obtain
\begin{equation}
    \mathcal{F}^{(k)}(\eta)
    = \sum_{\mathbf{j},\mathbf{j}'} \big|(M^{(k)}_\eta)_{\mathbf{j}\mathbf{j}'}\big|^2
    \;\ge\; \sum_{j=1}^{N} m_j^2,
\end{equation}
where
\begin{equation}
    m_j \equiv \langle j|^{\otimes k}\, M^{(k)}_\eta\, |j\rangle^{\otimes k}
    = \mathbb{E}_{\psi\sim\eta}\, |\langle j|\psi\rangle|^{2k}.
\end{equation}
By the Cauchy--Schwarz inequality, $\sum_j m_j^2 \ge \frac{1}{N}\big(\sum_j m_j\big)^2$, and $\sum_j m_j = \mathbb{E}_\eta\,\IPR_k$, hence
\begin{equation}
\label{eq:S_bound}
    \mathcal{F}^{(k)}(\eta) \;\ge\; \frac{1}{N}\big(\mathbb{E}_{\eta}\,\IPR_k\big)^2 .
\end{equation}
The derivation does not rely on any property of the basis $\{|j\rangle\}$, and it holds for any orthonormal basis $\{|b\rangle\}$, with $\IPR_k^{(b)} = \sum_{b} |\langle b|\psi\rangle|^{2k}$. The bound can therefore be optimized by choosing the basis in which the ensemble is most localized,
\begin{equation}
    \mathcal{F}^{(k)}(\eta)
    \ge \frac{1}{N}\max_{\{|b\rangle\}} \big(\mathbb{E}_{\eta}\IPR^{(b)}_k\big)^2
    \sim N^{-1-2(k-1)D^{\min}_k},
\end{equation}
where the maximum is taken after averaging over the ensemble, so that the same basis is used for all states, and $D^{\min}_k$ is the corresponding, smallest, fractal dimension. For the models considered in this work, the states are fractal in the computational basis, which is therefore the natural choice. In terms of the ratio of frame potentials,
\begin{equation}
\begin{split}
    \frac{\mathcal{F}^{(k)}(\mu_H)}{\mathcal{F}^{(k)}(\eta)} &\le \min\Big(1,\, \frac{N\, \mathcal{F}^{(k)}(\mu_H)}{\big(\mathbb{E}_\eta\, \IPR_k\big)^2}\Big) \\
    &\sim \min\big(1,\, k!\, N^{-(k-1)(1 - 2D_k)}\big) ,
\end{split}
\end{equation}
which vanishes for $N \to \infty$ as soon as $D_k < 1/2$. Since $D_k$ is non-increasing in $k$, $D_k < 1/2$ implies $D_{k'} < 1/2$ for all $k' > k$, so that the ensemble cannot be an approximate $k'$-design either.

% =====================================================================
\section{Frame potential of the SRPS}
\label{sec:S_SRPS}

In this section we compute the frame potential of the SRPS of Eq.~\eqref{eq:SRPS}. We consider two independent states, $\psi_j = r_j g_j N^{-D/2}$ and $\phi_j = r'_j g'_j N^{-D/2}$, with independent Gaussian variables $\{g_j\}$, $\{g'_j\}$ and Bernoulli variables $\{r_j\}$, $\{r'_j\}$ with probability $p = N^{D-1}$. By the norm concentration, we can treat the states as normalized at leading order.

\subsection{$k = 1$}

Writing $\langle \psi | \phi \rangle = \sum_j \psi^*_j \phi_j$,
\begin{equation}
    \mathcal{F}^{(1)}(\eta_S) = \frac{1}{N^{2D}} \sum_{i,j} \mathbb{E}\big[ r_i r'_i\, r_j r'_j \big]\, \mathbb{E}\big[ g^*_i g_j \big]\, \mathbb{E}\big[ g'_i g'^*_j \big] .
\end{equation}
The Gaussian averages give $\delta_{ij}$, and, since $r_j^2 = r_j$, the Bernoulli average gives $\mathbb{E}[r_j]\, \mathbb{E}[r'_j] = p^2$. Therefore,
\begin{equation}
    \mathcal{F}^{(1)}(\eta_S) = \frac{N p^2}{N^{2D}} = \frac{1}{N} ,
\end{equation}
independently of $D$. As expected, the SRPS form a $1$-design for any $D$. This it is not a surprising result since the states form a basis. 

\subsection{$k = 2$}

For $k = 2$,
\begin{equation}
\begin{split}
    \mathcal{F}^{(2)}(\eta_S)
    = \frac{1}{N^{4D}} \sum_{i,j,l,m} \; &\mathbb{E}\big[ r_i r_j r_l r_m \, r'_i r'_j r'_l r'_m \big] \\
    \times\, &\mathbb{E}\big[ g^*_i g_j g^*_l g_m \big]\, \mathbb{E}\big[ g'_i g^{\prime *}_j g'_l g^{\prime *}_m \big],
\end{split}
\end{equation}
where, by Wick's theorem, $\mathbb{E}[g^*_i g_j g^*_l g_m] = \delta_{ij}\delta_{lm} + \delta_{im}\delta_{lj}$, and similarly for the second state. If all the indices coincide, $i = j = l = m$, each Gaussian average equals $2$ and the Bernoulli average equals $p^2$, which gives $4 N p^2$. If $i \ne l$, the non-zero terms have $\{j, m\} = \{i, l\}$, each Gaussian average equals $1$ and the Bernoulli average equals $p^4$, which gives $2 N (N-1) p^4$. Therefore,
\begin{equation}
\label{eq:S_FP2_SRPS}
\begin{split}
    \mathcal{F}^{(2)}(\eta_S) &= \frac{4 N p^2 + 2 N (N-1) p^4}{N^{4D}} \\
    &= \frac{4}{N^{1 + 2D}} + \frac{2}{N^2}\Big(1 - \frac{1}{N}\Big) .
\end{split}
\end{equation}
The second term is the Haar value at leading order, $\mathcal{F}^{(2)}(\mu_H) = 2/[N(N+1)]$, while the first one is $(\mathbb{E}\, \IPR_2)^2/N$, with $\mathbb{E}\, \IPR_2 \simeq 2 N^{-D}$. The first term dominates for $D < 1/2$, so that
\begin{equation}
    \frac{\mathcal{F}^{(2)}(\mu_H)}{\mathcal{F}^{(2)}(\eta_S)} \xrightarrow{N \to \infty}
    \begin{cases}
        1 , & D > 1/2 , \\
        0 , & D < 1/2 .
    \end{cases}
\end{equation}
The two terms of Eq.~\eqref{eq:S_FP2_SRPS} are proportional to $N = N^{\underline{1}}$ and $N(N-1) = N^{\underline{2}}$, the numbers of ways of choosing one or two distinct configurations, where $N^{\underline{m}} = N!/(N-m)!$ is the falling factorial. Each distinct configuration contributes a factor $p^2$, one factor $p$ for each of the two states. 

This suggests that, for general $n$,
\begin{equation}
\label{eq:Fn_ansatz}
    \mathcal{F}^{(n)}(\eta_S) \simeq \frac{1}{N^{2nD}} \sum_{k=1}^{n} \alpha_{n,k}\, p^{2k} N^{\underline{k}} ,
\end{equation}
where the coefficients $\alpha_{n,k}$ do not depend on $N$ or $D$. In the next section, we compute the coefficients $\alpha_{n,k}$.
\subsection{General $k$}

For general $k$,
\begin{equation}
\label{eq:S_Fk_general}
\begin{split}
    \mathcal{F}^{(k)}(\eta_S) = \frac{1}{N^{2kD}} \sum_{\mathbf{s}, \mathbf{u}}
    \mathbb{E}_r[\cdots]\;
    &\mathbb{E}\Big[ \prod_{l=1}^{k} g^*_{s_l}\, g_{u_l} \Big] \\
    \times\, &\mathbb{E}\Big[ \prod_{l=1}^{k} g'_{s_l}\, g'^*_{u_l} \Big] ,
\end{split}
\end{equation}
where $\mathbf{s} = (s_1, \ldots, s_k)$ and $\mathbf{u} = (u_1, \ldots, u_k)$ collect the indices of the conjugated and non-conjugated variables of the first state, $s_l, u_l = 1, \ldots, N$, and $\mathbb{E}_r[\cdots] = \mathbb{E}\big[\prod_l r_{s_l} r_{u_l}\, r'_{s_l} r'_{u_l}\big]$ is the average over the Bernoulli variables. Since $\mathbb{E}[g^*_a g_b] = \delta_{ab}$ and $\mathbb{E}[g_a g_b] = 0$, Wick's theorem reads
\begin{equation}
\label{eq:S_Wick}
    \mathbb{E}\Big[ \prod_{l=1}^{k} g^*_{s_l}\, g_{u_l} \Big]
    = \sum_{\sigma \in \Sigma_k} \prod_{l=1}^{k} \delta_{s_l,\, u_{\sigma(l)}} .
\end{equation}
A permutation $\sigma$ contributes only if it maps each conjugated index onto an equal non-conjugated one, so that the average is non-zero only if $\mathbf{u}$ is a rearrangement of $\mathbf{s}$. If the value $j$ appears $n_j$ times in $\mathbf{s}$, with $\sum_j n_j = k$, there are $\prod_j n_j!$ such permutations, and the non-vanishing average equals $\prod_j n_j!$. The same holds for the second state.

\emph{The Haar case, $D = 1$.} For $D = 1$, $p = 1$ and Eq.~\eqref{eq:S_Fk_general} reduces to $G_k/N^{2k}$, with
\begin{equation}
\label{eq:S_Gk_def}
    G_k = \sum_{\mathbf{s}, \mathbf{u}} \mathbb{E}\Big[ \prod_{l=1}^{k} g^*_{s_l} g_{u_l} \Big]\,
    \mathbb{E}\Big[ \prod_{l=1}^{k} g'_{s_l} g'^*_{u_l} \Big] .
\end{equation}
For fixed $\mathbf{s}$, the $k!/\prod_j n_j!$ distinct rearrangements $\mathbf{u}$ each contribute $\big(\prod_j n_j!\big)^2$, so that the sum over $\mathbf{u}$ gives $k!\, \prod_j n_j!$. Grouping the vectors $\mathbf{s}$ according to their occupation numbers $(n_1, \ldots, n_N)$, each of which is realized by $k!/\prod_j n_j!$ vectors, and using that the number of occupation vectors with $\sum_j n_j = k$ is $\binom{N+k-1}{k}$,
\begin{equation}
\label{eq:S_Gk}
    G_k = k! \sum_{\mathbf{s}} \prod_j n_j!
    = (k!)^2 \binom{N+k-1}{k} = k!\, N^{\overline{k}} ,
\end{equation}
where $N^{\overline{k}} = (N+k-1)!/(N-1)!$ is the rising factorial. For large $N$, $\mathcal{F}^{(k)} \simeq G_k/N^{2k} \simeq k!/N^k$, the large-$N$ limit of the Haar value $\binom{N+k-1}{k}^{-1}$, as expected for Gaussian random states.

\emph{Decomposition in distinct configurations.} To include the Bernoulli variables, we decompose $G_k$ according to the number $m$ of distinct values in $\mathbf{s}$. Each vector $\mathbf{s}$ defines a partition of the positions $\{1, \ldots, k\}$ into $m$ blocks, two positions being in the same block if they carry the same value, and a partition with $m$ blocks of sizes $b_1, \ldots, b_m$ is realized by $N^{\underline{m}}$ vectors, the number of ways of assigning distinct values to its blocks. The number of partitions of $k$ objects into $m$ non-empty unordered blocks is the Stirling number of the second kind $S(k, m)$, so that $N^k = \sum_m S(k, m)\, N^{\underline{m}}$. In $G_k$, each partition is weighted by $\prod_i b_i!$, the number of ways of ordering the elements within each block. The weighted count, $\sum \prod_i b_i!$ over the partitions into $m$ blocks, is the number of partitions of $k$ objects into $m$ non-empty \emph{ordered} blocks, given by the Lah numbers, $L(k, m) = \frac{k!}{m!}\binom{k-1}{m-1}$. Therefore,
\begin{equation}
\label{eq:S_Gk_Lah}
    G_k = k! \sum_{m=1}^{k} L(k, m)\, N^{\underline{m}} ,
\end{equation}
which is consistent with Eq.~\eqref{eq:S_Gk}, since $\sum_m L(k, m)\, N^{\underline{m}} = N^{\overline{k}}$.

\subsection{Fractal case, $D < 1$.} 

We now include the Bernoulli variables. Since the Gaussian averages vanish unless $\mathbf{u}$ is a rearrangement of $\mathbf{s}$, and since $r_j^n = r_j$, the product of the Bernoulli variables reduces to one factor $r_j r'_j$ for each distinct configuration $j$, independently of its multiplicity. After averaging, each of the $m$ distinct configurations gives a factor $\mathbb{E}[r_j]\, \mathbb{E}[r'_j] = p^2$: it must belong to the supports of both states. Each term of Eq.~\eqref{eq:S_Gk_Lah} thus acquires a factor $p^{2m}$, with $p = N^{D-1}$, and
\begin{equation}
\label{eq:S_Frame_Lah}
    \mathcal{F}^{(k)}(\eta_S) \simeq \frac{k!}{N^{2kD}} \sum_{m=1}^{k} L(k, m)\, p^{2m}\, N^{\underline{m}} ,
\end{equation}
This is the exact result at the order of the norm concentration, and it is the expression used for the dotted lines of Fig.~\ref{fig:analytics}. For large $N$, $N^{\underline{m}} \simeq N^m$, and Eq.~\eqref{eq:S_Frame_Lah} reduces to Eq.~\eqref{eq:FP_SRPS} of the main text,
\begin{equation}
\label{eq:S_Fk_powers}
    \mathcal{F}^{(k)}(\eta_S) \simeq \frac{k!}{N^{2kD}} \sum_{m=1}^{k} L(k, m)\, N^{m(2D-1)} .
\end{equation}

\emph{The three regimes.} Since the exponent $m(2D-1)$ is monotonic in $m$, the sum is dominated by one of its endpoints. For $D > 1/2$, the dominant term is $m = k$, with $L(k, k) = 1$, which gives the Haar value $k!/N^k$. The leading correction comes from $m = k - 1$, with $L(k, k-1) = k(k-1)$, so that
\begin{equation}
\label{eq:S_ratio_above}
    \frac{\mathcal{F}^{(k)}(\mu_H)}{\mathcal{F}^{(k)}(\eta_S)} \simeq 1 - k(k-1)\, N^{-(2D-1)} , \qquad D > 1/2 .
\end{equation}
For $D < 1/2$, the dominant term is $m = 1$, with $L(k, 1) = k!$, which gives $\mathcal{F}^{(k)}(\eta_S) \simeq (k!)^2 N^{-1-2D(k-1)} = (\mathbb{E}\, \IPR_k)^2/N$, with $\mathbb{E}\, \IPR_k \simeq k!\, N^{-D(k-1)}$, i.e.\ it saturates the bound of Eq.~\eqref{eq:S_bound}, and
\begin{equation}
    \frac{\mathcal{F}^{(k)}(\mu_H)}{\mathcal{F}^{(k)}(\eta_S)} \simeq \frac{1}{k!}\, N^{-(k-1)(1-2D)} \to 0 , \qquad D < 1/2 .
\end{equation}
Exactly at the threshold, $D = 1/2$, all the terms of Eq.~\eqref{eq:S_Fk_powers} contribute at the same order,
\begin{equation}
\label{eq:S_Fk_threshold}
\begin{split}
    \mathcal{F}^{(k)}(\eta_S) &\simeq \frac{k!\, a_k}{N^k} , \\
    a_k &\equiv \sum_{m=1}^{k} L(k, m) = 1, 3, 13, 73, 501, \ldots ,
\end{split}
\end{equation}
so that the frame potential exceeds the Haar value by the finite factor $a_k$, and the ratio tends to $a_k^{-1}$: the threshold itself is not a design point. These three regimes give Eq.~\eqref{eq:ratio_SRPS} of the main text.

\emph{Maximal design order.} Equation~\eqref{eq:S_ratio_above} also shows up to which order the SRPS with $D > 1/2$ are approximate designs: the correction becomes of order one when $k^2 \sim N^{2D-1}$, i.e.\ for $k \sim N^{D - 1/2}$. For $D < 1/2$, instead, the design property fails at any order $k \ge 2$.

% =====================================================================
\section{Frame potential of multifractal states}
\label{sec:S_MF}

\emph{The ensemble.} We consider the states of Eq.~\eqref{eq:MF},
\begin{equation}
\label{eq:S_MF}
    \psi_j = \frac{\sigma_g\, g_j}{N^{\alpha_j/2}} ,
\end{equation}
where $g_j$ are i.i.d.\ complex Gaussian variables with zero mean and $\mathbb{E}|g_j|^2 = 1$, and the $\alpha_j$ are i.i.d.\ random variables with density
\begin{equation}
    \rho(\alpha) = \frac{N^{f(\alpha)-1}}{\int d\alpha\, N^{f(\alpha)-1}} ,
\end{equation}
so that the number of sites with $\alpha_j \in [\alpha, \alpha + d\alpha]$ is $N\rho(\alpha)\, d\alpha \sim N^{f(\alpha)}\, d\alpha$. Since every site carries a finite $\alpha_j$, the states have full support, $f(\alpha_0) = D_0 = 1$, with $f'(\alpha_0) = 0$. The saddle-point approximation gives
\begin{equation}
\label{eq:S_saddle}
    \mathbb{E}_{\alpha}\bigl[N^{-n\alpha}\bigr]
    \simeq \sqrt{\frac{f^{(2)}(\alpha_0)}{f^{(2)}(\alpha_n)}}\; N^{-\tau_n - 1},
\end{equation}
where $\tau_n = \min_\alpha [n\alpha - f(\alpha)]$ and $f'(\alpha_n) = n$. The variance is fixed by $\mathbb{E}\|\psi\|^2 = N\sigma_g^2\, \mathbb{E}_\alpha[N^{-\alpha}] = 1$, which, using $\tau_1 = 0$, gives
\begin{equation}
\label{eq:S_std}
    \sigma_g = \left(\frac{f^{(2)}(\alpha_0)}{f^{(2)}(\alpha_1)}\right)^{-1/4} .
\end{equation}

\emph{Norm concentration.} Expanding $\|\psi\|^{2q}$ with the multinomial theorem, and using $\mathbb{E}_g|\sigma_g g_j|^{2n} = n!\,\sigma_g^{2n}$,
\begin{equation}
    \mathbb{E}\|\psi\|^{2q}
    = q!\, \sigma_g^{2q}
    \sum_{\substack{n_1,\dots, n_N \ge 0\\ \sum_{j}n_j = q}}
    \prod_{j=1}^{N} \mathbb{E}_{\alpha}\bigl[N^{-n_j\alpha}\bigr] .
\end{equation}
The leading terms have $q$ sites with $n_j = 1$, and give $\mathbb{E}\|\psi\|^{2q} \simeq N^{\underline{q}}/N^q \to 1$. A site with $n_j = 2$ is suppressed by $N^{-\tau_2}$, so that the corrections are of order $q^2/N$ and $N^{-\tau_2}$, and the norm concentrates~\cite{Speicher2023,Vershynin2018}.

In the following we use the notation $e_n \equiv \mathbb{E}_\alpha\big[N^{-n\alpha}\big]$, with $e_0 = 1$, for the single-site moments, so that $\mathbb{E}|\psi_j|^{2n} = n!\, \sigma_g^{2n} e_n$, and the normalization reads $N \sigma_g^2 e_1 = 1$.

\subsection{$k = 1$}

For two independent realizations $\psi$ and $\psi'$, the Gaussian averages give $\mathbb{E}[\psi^*_i \psi_j] = \delta_{ij}\, \sigma_g^2 e_1$, so that
\begin{equation}
    \mathcal{F}^{(1)} = \sum_{j} \big( \mathbb{E}|\psi_j|^2 \big)^2 = N \big( \sigma_g^2 e_1 \big)^2 = \frac{1}{N} ,
\end{equation}
where we used the normalization. As the SRPS, the MF states form a $1$-design, for any spectrum $f(\alpha)$.

\subsection{$k = 2$}

For $k = 2$, Wick's theorem gives, as for the SRPS, two types of terms. If the four indices coincide, the average over the first state is $\mathbb{E}|\psi_j|^4 = 2\sigma_g^4 e_2$, and similarly for the second state, which gives $N (2\sigma_g^4 e_2)^2$. If two distinct sites $i \ne l$ appear, each average is $(\sigma_g^2 e_1)^2$, and there are $2N(N-1)$ such terms. Therefore,
\begin{equation}
\label{eq:S_FP2_MF}
\begin{split}
    \mathcal{F}^{(2)} &= 2N(N-1) \big(\sigma_g^2 e_1\big)^4 + 4N \sigma_g^8 e_2^2 \\
    &= \frac{2}{N^2}\Big(1 - \frac{1}{N}\Big) + \frac{\big(\mathbb{E}\, \IPR_2\big)^2}{N} ,
\end{split}
\end{equation}
where we used $\mathbb{E}\, \IPR_2 = N \cdot 2\sigma_g^4 e_2$. The first term is the Haar value at leading order, and the second one saturates the bound of Eq.~\eqref{eq:S_bound}. By Eq.~\eqref{eq:S_saddle}, $\mathbb{E}\, \IPR_2 \sim N^{-\tau_2} = N^{-D_2}$, so that the second term dominates for $D_2 < 1/2$, exactly as for the SRPS with $D$ replaced by $D_2$. For $k = 2$ there are no intermediate terms, and Eq.~\eqref{eq:S_FP2_MF} holds for any spectrum, without the concavity argument below.

\subsection{General $k$}

\emph{Frame potential.} For two independent realizations $\psi$ and $\psi'$, expanding $|\langle\psi|\psi'\rangle|^{2k}$ and using the independence of the two realizations,
\begin{equation}
    \mathcal{F}^{(k)} = \sum_{\mathbf{s}, \mathbf{u}}
    \Bigl| \mathbb{E}\Bigl[ \prod_{l=1}^{k} \psi^*_{s_l} \psi_{u_l} \Bigr] \Bigr|^2 ,
\end{equation}
with $\mathbf{s}, \mathbf{u} \in \{1, \dots, N\}^k$. By Wick's theorem, the average is non-zero only if $\mathbf{u}$ is a rearrangement of $\mathbf{s}$. Denoting by $m_j$ the number of times the site $j$ appears in $\mathbf{s}$, with $\sum_j m_j = k$, it equals $\sigma_g^{2k} \prod_j m_j!\, \mathbb{E}_\alpha[N^{-m_j\alpha}]$. Summing over the $k!/\prod_j m_j!$ rearrangements $\mathbf{u}$ and over the $k!/\prod_j m_j!$ sequences $\mathbf{s}$ with the same occupation numbers,
\begin{equation}
\label{eq:S_FP_m}
    \mathcal{F}^{(k)} \approx (k!)^2\, \sigma_g^{4k}
    \sum_{\substack{m_1, \dots, m_N \ge 0\\ \sum_j m_j = k}}
    \prod_{j=1}^{N} \Bigl( \mathbb{E}_\alpha\bigl[ N^{-m_j \alpha} \bigr] \Bigr)^2 .
\end{equation}

From the expression above, we can compute the leading order. We group the terms according to the number $v = k - s$ of occupied sites, with $0 \le s \le k-1$ and $\sum_j (m_j - 1) = s$. The occupied sites can be chosen in $\binom{N}{v} \simeq N^v/v!$ ways, and each of them contributes $\big(\mathbb{E}_\alpha[N^{-m_j\alpha}]\big)^2 \propto N^{-2\tau_{m_j} - 2}$, by Eq.~\eqref{eq:S_saddle}. A term thus scales as $N^{-\chi}$, with
\begin{equation}
    \chi = k - s + 2 \sum_{j} \tau_{m_j} .
\end{equation}
Since $\tau_q$ is concave with $\tau_1 = 0$, it satisfies $\tau_{a+1} + \tau_{b+1} \ge \tau_{a+b+1}$ for $a, b \ge 0$: moving all the excess multiplicity of two sites onto one of them, $(a+1, b+1) \to (a+b+1, 1)$, leaves the number of occupied sites unchanged and does not increase $\chi$. Hence $\sum_j \tau_{m_j} \ge \tau_{s+1}$, and
\begin{equation}
    \chi \ge k + 2\Bigl(\tau_{s+1} - \frac{s}{2}\Bigr) .
\end{equation}
The right-hand side is concave in $s$, so that the minimum is reached at one of the endpoints, $s = 0$ or $s = k - 1$. For $s = 0$, all the $k$ occupied sites have $m_j = 1$ and, using Eq.~\eqref{eq:S_std},
\begin{equation}
    (k!)^2 \binom{N}{k}
    \biggl( \sigma_g^{4}\, \frac{f^{(2)}(\alpha_0)}{f^{(2)}(\alpha_1)} \biggr)^{k} N^{-2k}
    \simeq \frac{k!}{N^{k}} ,
\end{equation}
the Haar value. For $s = k-1$, a single site carries $m_j = k$, which gives
\begin{equation}
    (k!)^2\, \sigma_g^{4k}\, \frac{f^{(2)}(\alpha_0)}{f^{(2)}(\alpha_k)}\, N^{-2\tau_k - 1}
    = \frac{\bigl(\mathbb{E}\,\IPR_k\bigr)^2}{N} ,
\end{equation}
where we used $\mathbb{E}\,\IPR_k = N k!\,\sigma_g^{2k}\,\mathbb{E}_\alpha[N^{-k\alpha}]$. Collecting the two terms, for $k \ge 2$,
\begin{equation}
\label{eq:S_FP_MF}
    \mathcal{F}^{(k)} \simeq \frac{k!}{N^{k}} + \frac{\bigl(\mathbb{E}\,\IPR_k\bigr)^2}{N} ,
\end{equation}
which is Eq.~\eqref{eq:FP_MF} of the main text. For $k = 1$ the two endpoints coincide and $\mathcal{F}^{(1)} \simeq 1/N$. The first term dominates for $k < 1 + 2\tau_k$, i.e.\ for $D_k > 1/2$, and the second one for $D_k < 1/2$. At $D_k = 1/2$ the two terms are of the same order, while, for a strictly concave $\tau_q$, all the intermediate terms are suppressed by a positive power of $N$. For the SRPS, $\tau_q$ is linear and all the terms contribute at the threshold, giving the factor $a_k$ of Eq.~\eqref{eq:ratio_SRPS}.

% =====================================================================
\section{Fractal dimensions of the parabolic spectrum}
\label{sec:S_Dq_parabolic}

In this section we derive the fractal dimensions $D_q$ of the MF states with the parabolic spectrum in the main text, cut at $f(\alpha) = 0$, which we use in the numerical tests.

By writing $|\psi_j|^2 = N^{-\alpha_j}$, and using that the number of configurations with $\alpha_j \in [\alpha, \alpha + d\alpha]$ is $N^{f(\alpha)}\, d\alpha$, the inverse participation ratios read
\begin{equation}
\label{eq:S_IPR_integral}
    \IPR_q = \sum_{j=1}^{N} N^{-q\alpha_j}
    \simeq  \int d\alpha\; e^{-[q\alpha - f(\alpha)] \ln N} .
\end{equation}
For $N \to \infty$, the integral is dominated by the minimum of the exponent, so that $\IPR_q \sim N^{-\tau_q}$, with
\begin{equation}
\label{eq:S_Legendre}
    \tau_q = \min_{\alpha} \big[ q\alpha - f(\alpha) \big] = q\alpha_q - f(\alpha_q) ,
    \qquad f'(\alpha_q) = q ,
\end{equation}
i.e.\ $\tau_q$ is the Legendre transform of $f(\alpha)$, and $D_q = \tau_q/(q - 1)$.

For $f(\alpha) = 1 - (\alpha - 1 - \gamma)^2/(4\gamma)$, we have $f'(\alpha) = -(\alpha - 1 - \gamma)/(2\gamma)$, so that the saddle-point condition gives $\alpha_q = 1 + \gamma - 2\gamma q$, and
\begin{equation}
\begin{split}
    \tau_q &= q (1 + \gamma - 2\gamma q) - 1 + \frac{(2\gamma q)^2}{4\gamma} \\
    &= (q - 1)(1 - \gamma q) ,
\end{split}
\end{equation}
i.e.\ $D_q = 1 - \gamma q$. As a check, $\tau_1 = 0$, as required by the normalization, and $\tau_0 = -f(\alpha_0) = -1$, i.e.\ $D_0 = 1$: the states have full support.

With the cut, the minimum in Eq.~\eqref{eq:S_Legendre} is taken over $\alpha \ge \alpha_- = (1 - \sqrt{\gamma})^2$, where $f(\alpha_-) = 0$. The saddle point lies inside this domain, $\alpha_q \ge \alpha_-$, as long as $1 + \gamma - 2\gamma q \ge 1 - 2\sqrt{\gamma} + \gamma$, i.e.\ for $q \le 1/\sqrt{\gamma}$, and the result above holds. For $q > 1/\sqrt{\gamma}$, the exponent $q\alpha - f(\alpha)$ is increasing on the whole domain, and its minimum is at the edge, $\alpha = \alpha_-$, which gives $\tau_q = q\alpha_- - f(\alpha_-) = q\alpha_-$. Therefore,
\begin{equation}
\label{eq:S_Dq_parabolic}
    D_q =
    \begin{cases}
        1 - \gamma q , & 0 \le q \le 1/\sqrt{\gamma} , \\[2mm]
        \dfrac{q\, (1 - \sqrt{\gamma})^2}{q - 1} , & q > 1/\sqrt{\gamma} ,
    \end{cases}
\end{equation}
where the two branches join continuously at $q = 1/\sqrt{\gamma}$, with $\tau_q = (1 - \sqrt{\gamma})^2/\sqrt{\gamma}$. 

The threshold $D_k = 1/2$ is reached at $\gamma = 1/4$ for $k = 2$, on the first branch. For $k = 4$, since $4 > 1/\sqrt{\gamma}$ for $\gamma > 1/16$, it lies on the second branch, $\frac{4}{3}(1 - \sqrt{\gamma})^2 = \frac{1}{2}$, i.e.\ $\gamma = (1 - \sqrt{3/8})^2 \simeq 0.150$. These are the values marked by the vertical lines in Fig.~\ref{fig:analytics}.

\section{Preparation of SRPS in quantum simulators}
\label{sec:S_circuits}

In this section, we descrbe how SRPS can be prepared with random circuits built from standard gates. A random state on a fraction $N^{D-1}$ of the configurations is obtained with a brickwork circuit of random two-qubit gates conserving the magnetization. Starting from a product state with $N_\uparrow = \nu L$ spins up, it generates a random state on the $\binom{L}{N_\uparrow}$ configurations of the sector, after a depth $\gtrsim L^2 \ln L$ set by the diffusion of the conserved charge~\cite{Hearth2026}. Its fractal dimension, $D = \log_2 \binom{L}{N_\uparrow}/L$, is tuned by the filling and approaches the binary entropy $h(\nu)$ for $L \to \infty$, so that $D < 1/2$ for $\nu \lesssim 0.11$. The support of these states, however, is the highly structured set of configurations with fixed magnetization, which cannot be removed by single-qubit or SWAP gates. In a second step, we therefore apply a random permutation circuit, a brickwork of random two-qubit gates that permute the four configurations $|00\rangle, |01\rangle, |10\rangle, |11\rangle$. Permutation gates only relabel the configurations, and hence leave all the $\IPR_q$, and all the $D_q$, exactly unchanged, while they scatter the support over the configuration space.

\begin{figure}[t]
    \centering
    \figfile{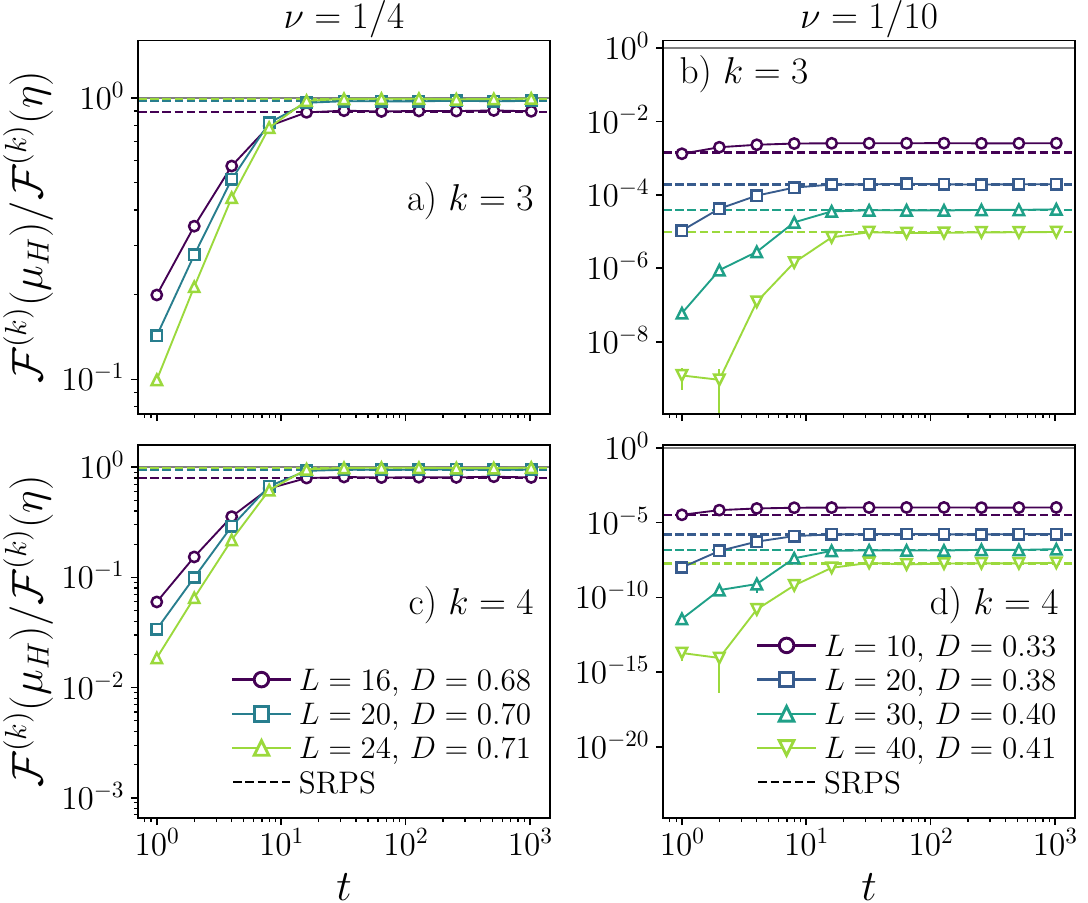}
    \caption{Preparation of SRPS with a random permutation circuit. Ratio $\mathcal{F}^{(k)}(\mu_H)/\mathcal{F}^{(k)}(\eta)$ for $k = 3$ (a, b) and $k = 4$ (c, d) as a function of the number of layers $t$ of the permutation circuit, applied to random states in the sector with $N_\uparrow = \nu L$ spins up. a), c) $\nu = 1/4$, $D \simeq 0.68$--$0.71 > 1/2$, for $L = 16, 20, 24$. b), d) $\nu = 1/10$, $D \simeq 0.33$--$0.40 < 1/2$, for $L = 10, 20, 30$. Dashed lines: SRPS with the same support size; gray line: Haar value.}
    \label{fig:S_circuit}
\end{figure}

Figure~\ref{fig:S_circuit} shows the resulting ratio $\mathcal{F}^{(k)}(\mu_H)/\mathcal{F}^{(k)}(\eta)$, for $k = 3, 4$, as a function of the number of layers $t$ of the permutation circuit, starting from random states in the sector with $\nu = 1/4$ ($D > 1/2$) and $\nu = 1/10$ ($D < 1/2$). Since the states always have exactly $\binom{L}{N_\uparrow}$ non-zero amplitudes, the simulation can reach $L = 30$. After a number of layers growing approximately linearly with $L$, the ratio saturates at the value of the SRPS with the same support size: it approaches one for $D > 1/2$, while it remains small and decreases with $L$ for $D < 1/2$. For qubits, two-qubit permutation gates are Clifford gates, and do not generate all the permutations of the configurations~\cite{Bertini2025}. This has no visible effect on the frame potential up to $k = 4$; fully random supports can be obtained by including Toffoli gates, or with qudits~\cite{Bertini2025}.

\emph{The $U(1)$ circuit.} The first step uses random two-qubit gates conserving the magnetization,
\begin{equation}
\label{eq:S_U1_gate}
    U_{i,i+1} = e^{i\phi_1} |00\rangle\langle 00| + e^{i\phi_2} |11\rangle\langle 11| + \!\!\!\sum_{a,b \in \{01, 10\}}\!\!\! u_{ab}\, |a\rangle\langle b| ,
\end{equation}
with random phases $\phi_{1,2}$ and $u$ a Haar-random $2 \times 2$ unitary, arranged in a brickwork structure, or, equivalently, a $U(1)$-symmetric chaotic Floquet evolution. Such circuits keep the state within the sector with fixed $N_\uparrow$, and generate approximate $k$-designs within the sector after a depth that, due to the diffusive transport of the conserved charge, scales as $\gtrsim k L^2 \ln L$~\cite{Hearth2026}. The resulting state is a random state on the $\binom{L}{N_\uparrow}$ configurations of the sector, with fractal dimension
\begin{equation}
\label{eq:S_D_U1}
\begin{split}
    D &= \frac{1}{L} \log_2 \binom{L}{N_\uparrow} \;\xrightarrow{L \to \infty}\; h(\nu) , \\
    h(\nu) &= -\nu \log_2 \nu - (1-\nu) \log_2 (1-\nu) ,
\end{split}
\end{equation}
where $\nu = N_\uparrow/L$ is the filling and $h(\nu)$ the binary entropy, so that $D < 1/2$ requires $\nu \lesssim 0.11$.

\emph{Why a second step is needed.} The states generated by the $U(1)$ circuit are not SRPS: their support is not a random subset of the configurations, but the structured set of all configurations with exactly $N_\uparrow$ spins up. This structure has measurable consequences. For instance, for a bipartition into two halves, the reduced density matrix only involves the configurations of each half with approximately $\nu L/2$ spins up, so that the entanglement entropy is roughly halved with respect to that of an SRPS with the same $D$, and the frame potential is far from the SRPS value. The structure cannot be removed by single-qubit operations, such as random spin flips $\sigma^x_i$, nor by SWAP gates, since both map the set of configurations with fixed $N_\uparrow$ onto a translated or relabeled copy of the same set, without changing its structure.

\emph{Permutation gates.} The random permutation circuit, instead, combines different bits, and scatters the support over the configuration space, while leaving all the amplitudes, and hence all the $\IPR_q$, unchanged. For qubits, the $24$ permutations of the configurations of two qubits are combinations of $\sigma^x$, CNOT, and SWAP gates, i.e.\ Clifford gates~\cite{Bertini2025}, and the circuit does not generate all the permutations of the $2^L$ configurations. Fully random permutations can be generated by including three-qubit Toffoli gates, or with qudits of local dimension $q \ge 3$, for which random permutation circuits are chaotic and efficiently randomize the configurations~\cite{Bertini2025}. In our simulations, the frame potential of the states generated by two-qubit permutation gates coincides with that of the SRPS with the same support size up to $k = 4$, within our accuracy.

In our numerical simulations, we start directly from a Haar-random state in the sector with $N_\uparrow = \nu L$ spins up, i.e.\ from normalized complex Gaussian amplitudes on its $\binom{L}{N_\uparrow}$ configurations, which corresponds to the late-time state of the $U(1)$ circuit, and we apply $t$ layers of a brickwork of random two-qubit permutation gates with periodic boundary conditions. Since a permutation maps each configuration onto a single configuration, the state always has exactly $\binom{L}{N_\uparrow}$ non-zero amplitudes, which never change, and only the list of the corresponding configurations has to be updated. The cost of the simulation therefore scales with $\binom{L}{N_\uparrow}$ rather than with $2^L$, which gives access to $L = 24$ for $\nu = 1/4$ and to $L = 30$ for $\nu = 1/10$. We consider $\nu = 1/4$, with $D \simeq 0.68$--$0.71$ for $L = 16$--$24$, and $\nu = 1/10$, with $D \simeq 0.33$--$0.40$ for $L = 10$--$30$. 

% =====================================================================
\section{Rosenzweig--Porter model}
\label{sec:S_RP}

The Rosenzweig--Porter (RP) model~\cite{Kravtsov2015} is the simplest random-matrix model with a fractal phase,
\begin{equation}
\label{eq:S_RP}
    H^{\mathrm{RP}} = \sum_{j} \epsilon_j\, |j\rangle\langle j| + \frac{1}{N^{\gamma/2}} \sum_{i,j} h_{ij}\, |i\rangle\langle j| ,
\end{equation}
where the on-site energies $\epsilon_j$ are i.i.d.\ random variables with finite mean and variance, and $h_{ij}$ is drawn from the Gaussian unitary ensemble (GUE). The parameter $\gamma$ controls the strength of the hopping with respect to the on-site disorder, and the eigenstates undergo two transitions~\cite{Kravtsov2015}. For $\gamma < 1$, the hopping dominates and the eigenstates are ergodic, $D = 1$. For $\gamma > 2$, the hopping is a weak perturbation and the eigenstates are localized, $D = 0$. In the intermediate phase, $1 < \gamma < 2$, each eigenstate hybridizes resonantly with the $\sim N^{2-\gamma}$ sites whose on-site energies lie within an energy window of width $\Gamma \sim N^{1-\gamma}$ around its energy, the Fermi-golden-rule width of the hopping. The eigenstates are therefore fractal, with a single fractal dimension $D = 2 - \gamma$, and in this sense they are a physical realization of the SRPS: random amplitudes on a support of $N^{D}$ configurations, with $D$ tuned continuously by $\gamma$. The threshold $D = 1/2$ of Eq.~\eqref{eq:ratio_SRPS} corresponds to $\gamma = 3/2$.

In out simulations, we take one eigenstate per realization, from the middle of the spectrum. The eigenstates are complex, so that the reference is the unitary Haar measure.

\begin{figure}[t]
    \centering
    \figfile{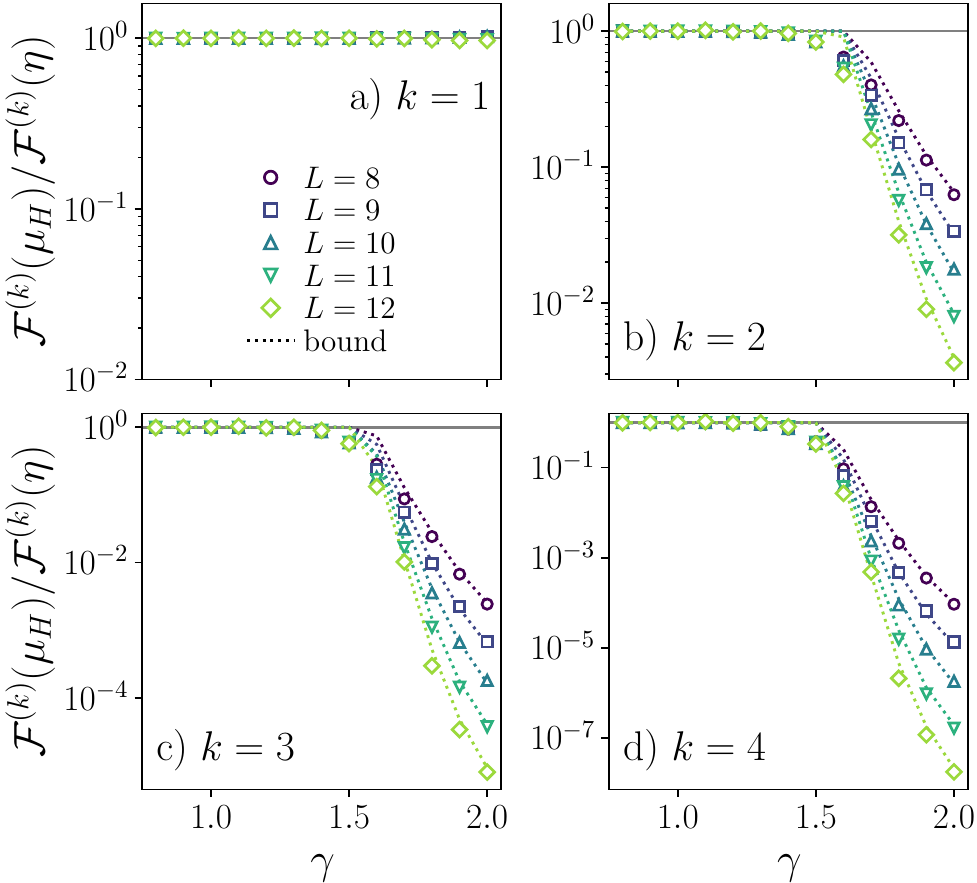}
    \caption{Ratio of frame potentials $\mathcal{F}^{(k)}(\mu_H)/\mathcal{F}^{(k)}(\eta)$ for the Rosenzweig--Porter model, Eq.~\eqref{eq:S_RP}, as a function of $\gamma$ for $L = 8, \ldots, 12$ ($N = 2^L$). a)--d) $k = 1, 2, 3, 4$. Here $\eta$ is the ensemble of eigenvectors taken from the middle of the spectrum, one per disorder realization, and $\mathcal{F}^{(k)}(\mu_H)$ is the unitary Haar value. The eigenstates are ergodic for $\gamma < 1$, fractal with $D = 2 - \gamma$ for $1 < \gamma < 2$, and localized for $\gamma > 2$, so that the threshold $D = 1/2$ corresponds to $\gamma = 3/2$. Dotted lines (same color for each $L$): bound of Eq.~\eqref{eq:bound}; gray line: Haar value.}
    \label{fig:S_RP}
\end{figure}

Figure~\ref{fig:S_RP} shows the ratio $\mathcal{F}^{(k)}(\mu_H)/\mathcal{F}^{(k)}(\eta)$ for $k = 1, \ldots, 4$ as a function of $\gamma$, for $L = 8, \ldots, 12$, $N = 2^L$. For $k = 1$, $\mathcal{F}^{(1)}(\mu_H)/\mathcal{F}^{(1)}(\eta) = 1$ for all $\gamma$, since the ensemble average of the eigenstate projectors is the identity, $\mathbb{E}_\eta |\psi\rangle\langle\psi| = \mathbb{I}/N$, by the statistical invariance of the model under permutations of the sites. For $k \ge 2$, the ratio remains equal to one in the whole ergodic phase, $\gamma < 1$, and also in the fractal phase, as long as $\gamma < 3/2$, i.e.\ $D > 1/2$. In this regime, the eigenstates reproduce the Haar moments up to $k = 4$ within our accuracy, although they are non-ergodic and supported on a vanishing fraction $N^{-(\gamma - 1)}$ of the Hilbert space. This is the physical counterpart of the result of Eq.~\eqref{eq:ratio_SRPS} for $D > 1/2$.

For $\gamma > 3/2$, i.e.\ $D < 1/2$, the ratio drops and decreases with increasing $L$, faster for larger $k$, signaling the breakdown of the design property, as predicted by Eq.~\eqref{eq:ratio_SRPS}. In this regime, the data approach the bound of Eq.~\eqref{eq:bound}, shown by the dotted lines, evaluated with the numerical $\mathbb{E}_\eta\, \IPR_k$. The deviation from a design is thus controlled entirely by the inverse participation ratio of the eigenstates, as for the SRPS, for which the bound is saturated for $D < 1/2$. Deep in the localized phase, $\gamma > 2$, the eigenstates are close to single sites, $\IPR_k \simeq 1$, and the ratio approaches the bound $k!\, N^{1-k}$.

The transition between the two regimes is smoother than for the SRPS, and its position drifts with $L$. This is expected: close to $\gamma = 3/2$, the corrections of Eq.~\eqref{eq:ratio_SRPS} decay as $N^{-|2D - 1|} = N^{-|2\gamma - 3|}$, and therefore become very slow, while the fractal dimension itself has finite-size corrections of order $1/\ln N$, which, for the accessible sizes, smear the transition over a window of width $\sim 1/\ln N$ in $\gamma$. Within these limitations, the data are consistent with a threshold at $\gamma = 3/2$, i.e.\ at $D = 1/2$.

\begin{figure}[t]
    \centering
    \figfile{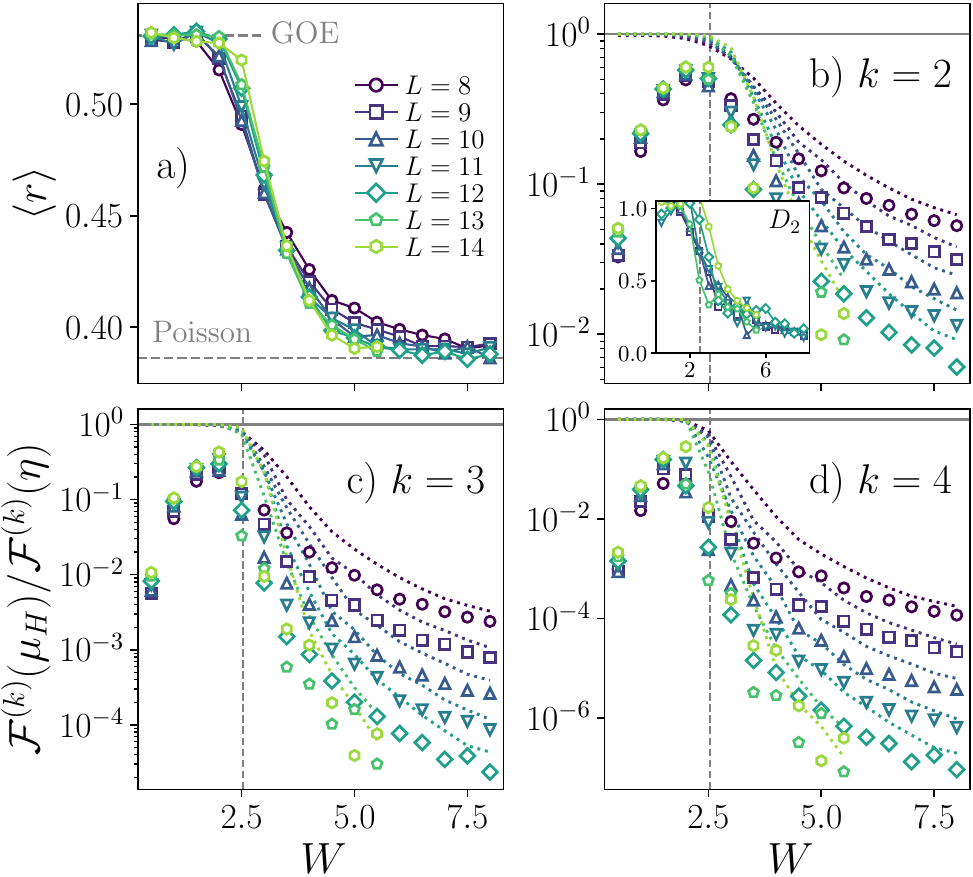}
\caption{Random quantum Ising chain of Eq.~\eqref{eq:S_Imbrie} as a function of the disorder strength $W$, for $L = 8, \ldots, 12$. a) Mean ratio of consecutive level spacings $\langle r \rangle$ of the eigenvalues closest to $E = 0$ (lines are guides for the eye); dashed lines: GOE and Poisson values. b)--d) Ratio $\mathcal{F}^{(k)}(\mu_H)/\mathcal{F}^{(k)}(\eta)$ for $k = 2, 3, 4$, with $\eta$ the ensemble of (real) mid-spectrum eigenvectors, one per disorder realization, and $\mu_H$ the orthogonal Haar measure. Dotted lines (same color for each $L$): Eq.~\eqref{eq:ratio_MF}, evaluated with the numerical $\mathbb{E}\,\IPR_k$ and the exact orthogonal Haar value; gray line: Haar value. Inset in b): annealed fractal dimension $D_2$ from the discrete logarithmic derivative of $\mathbb{E}\,\IPR_2$ between consecutive system sizes. Vertical dashed lines: $W^*$, at which $\langle r \rangle$ for $L = 12$ departs from the GOE value, $\tilde{r} = 0.9$.}
    \label{fig:S_Imbrie}
\end{figure}

% =====================================================================
\section{Random-field quantum Ising chain}
\label{sec:S_Imbrie}

As a second many-body example, and as a Hamiltonian counterpart of the Floquet chain of the main text, we consider the random quantum Ising chain studied by Imbrie~\cite{Imbrie2016}, for which the existence of the MBL phase has been established at strong disorder under a mild assumption on level statistics,
\begin{equation}
\label{eq:S_Imbrie}
    H = \sum_{i=1}^{L} \sigma^x_i + \sum_{i=1}^{L} h_i\, \sigma^z_i + V \sum_{i=1}^{L} J_i\, \sigma^z_i \sigma^z_{i+1} ,
\end{equation}
with periodic boundary conditions, $h_i$ i.i.d.\ random variables uniformly distributed in $[-W, W]$, $J_i$ uniformly distributed in $[0.8, 1.2]$, and $V = 1$. Numerically, the MBL transition of this model has been located at $W_c \simeq 3.5$~\cite{ABANIN2021, GDT2021}. Since $\operatorname{Tr} H = 0$, the infinite-temperature energy is $E = 0$, where the density of states is maximal. For each disorder realization, we therefore consider the eigenvector closest to $E = 0$, computed with shift-invert diagonalization. Since $H$ is real, its eigenvectors can be chosen real, the reference is the orthogonal Haar measure, and the ergodic level statistics is that of the Gaussian orthogonal ensemble (GOE).

Figure~\ref{fig:S_Imbrie}~a) shows the mean ratio of consecutive level spacings $\langle r \rangle$ of the eigenvalues around $E = 0$. It takes the GOE value $\simeq 0.531$ for $W \lesssim 2$ and approaches the Poisson value at strong disorder, with a crossover around $W \simeq 3$ that depends only weakly on $L$, consistently with $W_c \simeq 3.5$. For the largest system size, $L = 12$, the level statistics departs from GOE at $W^* \simeq 2.3$, defined, as for the Floquet chain, by $\tilde r = (\langle r \rangle - r_{\mathrm{P}})/(r_{\mathrm{GOE}} - r_{\mathrm{P}}) = 0.9$ (vertical dashed lines).

\emph{Localized regime.} For $W > W^*$, the ratio $\mathcal{F}^{(k)}(\mu_H)/\mathcal{F}^{(k)}(\eta)$, Fig.~\ref{fig:S_Imbrie}~b)--d), decreases rapidly with $W$ and with the system size, faster for larger $k$, and it remains below the bound of Eq.~\eqref{eq:bound}, as it must. Contrary to the Floquet chain, however, the bound is not saturated: at strong disorder the data lie up to an order of magnitude below it. The bound captures only the contribution of pairs of eigenstates concentrated on the same configuration, while for the Imbrie chain the eigenstates of different realizations are also correlated beyond the participation ratio: at strong disorder, the mid-spectrum eigenstates are close to the classical configurations of the Ising part of $H$ with energy close to zero, which form a structured subset of the configuration space. Consistently, the fractal dimension $D_2$, shown in the inset of panel b), is close to one for $W \lesssim W^*$, starts to decrease exactly where the level statistics departs from GOE, and reaches small values, $D_2 \simeq 0.1$--$0.2$, at strong disorder.

\emph{Ergodic regime.} The most striking difference with respect to the Floquet chain appears for $W < W^*$. Although the level statistics is GOE and $D_2 \simeq 1$, the frame potential remains far from the Haar value: the ratio reaches at most $\simeq 0.5$ for $k = 2$, and much smaller values for $k = 3, 4$, it decreases again at weak disorder, and it shows no clear tendency to approach one with increasing $L$. We attribute this behavior to two finite-size effects, both absent in the Floquet chain. First, energy is conserved, and the eigenstates are selected in a narrow energy window around $E = 0$. Their ensemble average is therefore not the identity, but a microcanonical projector, $\mathbb{E}_\eta |\psi\rangle\langle\psi| \simeq \Pi_{E \simeq 0}/\operatorname{Tr} \Pi_{E \simeq 0}$, with a weight on each configuration $|j\rangle$ that depends on its diagonal energy $\langle j|H|j\rangle$. Since the width of the many-body density of states grows only as $\sqrt{L}$, this energy dependence of the moments is a significant effect at the accessible sizes, and it prevents the ensemble from reproducing the Haar moments already at low orders. In the Floquet chain, instead, energy is not conserved, and the eigenstates are expected to be featureless at infinite temperature. Second, at weak disorder the random fields are small, so that different realizations of the Hamiltonian, and hence their mid-spectrum eigenvectors, are strongly correlated. Independent draws from $\eta$ are then not independent enough to mimic Haar-random states, and the frame potential is enhanced. This effect becomes stronger as $W \to 0$, where the model approaches the random-bond transverse-field Ising chain, which is integrable, and it explains why the ratio decreases again at weak disorder.

\emph{Comparison with the Floquet chain.} Both effects are specific to Hamiltonian systems with weak disorder, and they make the Imbrie chain a less clean test of the threshold $D_k = 1/2$ than the Floquet chain. Nevertheless, two features of the main text survive. In the localized regime, the frame potential is far from the Haar value and below the bound of Eq.~\eqref{eq:bound}, consistently with $D_k < 1/2$. Moreover, the departure of the ratio $\mathcal{F}^{(k)}(\mu_H)/\mathcal{F}^{(k)}(\eta)$ from its maximal value, the departure of $\langle r \rangle$ from GOE, and the decrease of $D_2$ occur at the same disorder strength, (within accessible system sizes) without an intermediate window where the eigenstates are fractal with $D_k > 1/2$. Within the accessible sizes, this is again consistent with a jump of the fractal dimensions across the MBL transition~\cite{Mace2019, GDT2021}. Reducing the two finite-size effects, e.g.\ by resolving the frame potential in energy is left for future work.

\end{document}